\ifdefined\pdfminorversion\pdfminorversion=7\relax\fi
\documentclass[letterpaper,journal,twoside]{IEEEtran}
\usepackage[T1,OT1]{fontenc}
\DeclareTextCompositeCommand{\'}{OT1}{c}{{\fontencoding{T1}\fontfamily{lmr}\selectfont\'c}}
\usepackage{amsmath,amsfonts,amssymb,amsthm}
\usepackage{array}
\usepackage{booktabs}
\usepackage{multirow}
\usepackage{textcomp}
\usepackage{stfloats}
\usepackage{url}
\usepackage{graphicx}
\usepackage{cite}
\usepackage{xcolor}
\newtheorem{theorem}{Theorem}
\newtheorem{lemma}{Lemma}
\newtheorem{proposition}{Proposition}
\newtheorem{corollary}{Corollary}
\theoremstyle{remark}

\newcommand{\N}{\mathcal{N}}
\newcommand{\E}{\mathbb{E}}
\newcommand{\Prob}{\mathbb{P}}
\newcommand{\Rw}{R^{\star}}
\newcommand{\Rup}{\overline{R}}
\newcommand{\Rlo}{\underline{R}}

\newcommand{\Apps}[4]{Appendices~\ref{#1} and~\ref{#3}}
\newcommand{\App}[2]{(Appendix~\ref{#1})}
\newcommand{\AppsTo}[4]{Appendices~\ref{#1}--\ref{#3}}

\IEEEaftertitletext{\vspace{-1.1\baselineskip}}
\AtBeginDocument{%
\setlength{\dbltextfloatsep}{6pt plus 2pt minus 2pt}%
\setlength{\textfloatsep}{6pt plus 2pt minus 2pt}%
\setlength{\dblfloatsep}{5pt plus 1pt minus 1pt}%
\setlength{\floatsep}{5pt plus 1pt minus 1pt}%
\setlength{\abovecaptionskip}{1pt}%
\setlength{\abovedisplayskip}{3pt plus 3pt minus 2pt}%
\setlength{\belowdisplayskip}{3pt plus 3pt minus 2pt}%
\setlength{\abovedisplayshortskip}{0pt plus 2pt}%
\setlength{\belowdisplayshortskip}{2pt plus 2pt minus 1pt}%
\setlength{\jot}{1pt}%
\setlength{\parskip}{0pt plus 1pt}}
\makeatletter
\def\section{\@startsection{section}{1}{\z@}{1.6ex plus 1ex minus .6ex}{0.6ex plus .4ex}{\normalfont\normalsize\centering\scshape}}
\def\subsection{\@startsection{subsection}{2}{\z@}{1.4ex plus 1ex minus .5ex}{0.4ex plus .3ex}{\normalfont\normalsize\itshape}}
\def\thm@space@setup{\thm@preskip=3pt plus 2pt minus 1pt \thm@postskip=3pt plus 2pt minus 1pt}
\makeatother

\makeatletter
\let\tsg@titlepage\ps@IEEEtitlepagestyle
\def\ps@IEEEtitlepagestyle{\tsg@titlepage\def\@oddfoot{\hfil\parbox{0.72\textwidth}{\centering\footnotesize This work has been submitted to the IEEE for possible publication. Copyright may be transferred without notice, after which this version may no longer be accessible.}\hfil}\let\@evenfoot\@oddfoot}
\makeatother
\makeatletter
\let\tsg@bibitem\bibitem
\def\bibitem#1{\tsg@bibitem{#1}\leavevmode\looseness=-1\relax\ignorespaces}
\makeatother

\begin{document}
\bstctlcite{IEEEexample:BSTcontrol}

\title{Certified Risk Intervals for Latent Coordinated Cyberattacks on Distribution Terminals With Unknown Recovery-Time Distributions}

\author{Mingyi~Chen, Xuan~Wu,~\IEEEmembership{Member,~IEEE}, Kaitai~Yang\textsuperscript{*}, Xian~Liu, and~Qinglang~Li%
\thanks{This work was supported by the National Natural Science Foundation of China under Grant U25B2027. \textit{(Corresponding author: Kaitai Yang.)}}%
\thanks{M. Chen, X. Wu, K. Yang, X. Liu, and Q. Li are with Hunan University, Changsha 410006, China (e-mail: \mbox{MingYiChen@hnu.edu.cn}; \mbox{wuxuan@hnu.edu.cn}; \mbox{s2409w870@hnu.edu.cn}).}}

\markboth{Preprint}%
{Chen \MakeLowercase{\textit{et al.}}: Certified Risk Intervals for Latent Coordinated Cyberattacks on Distribution Terminals}

\maketitle

\begin{abstract}
An adversary can stay latent in several terminals controlling distribution switches, then strike them together to cut normal supply and the backup path. The best choice among hardening, faster detection, and faster recovery depends on how much load is lost, how often terminals are struck together, and how long outages overlap. The overlap depends on recovery-time distributions, but records are few, and a wrong assumption can understate risk or reorder the options. This paper derives certified intervals for worst-case risk, the largest long-run average load loss over all attack strategies and independent recovery-time distributions with given means. Computing it is hard because the adversary adapts to recovery progress. A linear program limiting strikes and outage overlap gives the upper bound, and feasible strategies give the lower bound. On the IEEE 123-node feeder, the bounds differ by at most about 1.3\% and order 43\% of option pairs for all distributions. On a 240-node system, if the expected remaining recovery time never exceeds the mean, the intervals order 93\% of pairs, and recovering one terminal faster ranks first, reducing worst-case risk by at least 28\%. Assuming exponential recovery understates base-case risk by at least 56\% and ranks hardening this terminal first.
\end{abstract}

\begin{IEEEkeywords}
Cyber-physical distribution system, coordinated cyberattack, risk assessment, recovery-time uncertainty, defense prioritization, three-phase unbalanced restoration.
\end{IEEEkeywords}

\section{Introduction}
\IEEEPARstart{A}{fter} a fault on a distribution feeder, an operator remotely opens sectionalizing switches to isolate the fault and closes tie switches to restore supply from neighboring feeders. Each switch is controlled by a feeder terminal unit or a similar field device, called a terminal in this paper. An adversary who compromises these terminals can open the switches and block the operator's commands. In December 2015, attackers remotely opened breakers at three Ukrainian distribution companies and cut power to about 225,000 customers for several hours. The attackers appear to have gained access to the control systems more than six months earlier~\cite{lee2016ukraine}. In December 2025, an attack on at least 30 wind and solar farms in Poland damaged remote terminal units, and the distribution system operators lost remote control of these farms although generation continued~\cite{certpolska2026energy}. An adversary who stays hidden in several terminals and then attacks them together can cut the normal supply path and also block the backup path.

\begin{figure*}[!t]
\centering
\includegraphics[width=\textwidth]{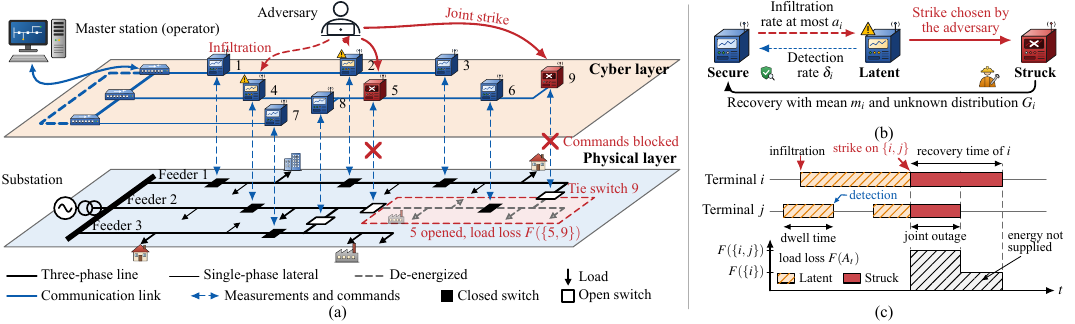}
\caption{From terminal states to energy not supplied. (a) Terminals 2 and 4 are latent. Terminals 5 and 9 are struck. (b) State transitions of terminal $i$. (c) When terminal $j$ recovers, the load loss falls from $F(\{i,j\})$ to $F(\{i\})$. The hatched area under the curve gives the energy not supplied.}
\label{fig:model}
\end{figure*}

The load loss from such a joint attack can far exceed the sum of the losses from attacking each terminal alone. In Fig.~\ref{fig:model}(a), terminal 5 controls the normally closed sectionalizing switch 5, and terminal 9 the normally open tie switch 9. An attack that holds a terminal's switch open and blocks commands until the terminal recovers is called a strike, and the time from the strike to the recovery is called the terminal's outage. If only terminal 5 is struck, the operator can close switch 9 to supply the downstream customers from a neighboring feeder, provided that phase voltages and line currents stay within limits. If only terminal 9 is struck, no customer loses supply. If both are struck together, however, the downstream customers lose supply until either terminal recovers.

An adversary can prepare a joint strike by infiltrating, i.e., compromising, terminals one by one on different days [Fig.~\ref{fig:model}(b)]. An infiltrated terminal that still operates normally is called latent. If the operator detects the infiltration before a strike, the terminal becomes secure again. The time from infiltration to detection is called the dwell time. In global intrusions investigated by Mandiant, the median dwell time was 16 days in 2022 and 10 days in 2023~\cite{mtrends2024}, so several terminals can be latent together. By waiting, the adversary can infiltrate more terminals, but the operator also has more time to detect past infiltrations.

To reduce the load loss, the operator can harden terminals against infiltration, detect infiltrations faster, or recover struck terminals faster. Hardening makes infiltration less frequent, faster detection leaves fewer terminals latent together, and faster recovery shortens the overlap of outages. To decide which measure to apply first and at which terminals, the operator compares defense options by their risk, i.e., the long-run average load loss after reconfiguration. This risk depends on three quantities: how much load is lost when a set of terminals is struck, how often several terminals are struck together, and how long their outages overlap [Fig.~\ref{fig:model}(c)].

How much load is lost depends on how much the operator can restore by reconfiguring the feeder. Feeder automation studies compute risk from the probability and outage cost of an attack on one terminal~\cite{dai2019risk}, measure how attack types affect network operation~\cite{zeng2024general}, or compute the energy not supplied when denial-of-service attacks accompany a line fault~\cite{qin2024risk}. Restoration studies consider uncertainty about which devices are compromised~\cite{gao2025robust} or coordinate repairs after cyberattacks and line faults~\cite{zeng2026enhancing}. These studies mainly show how much load is lost after a given attack. However, the terminals that cause the largest load loss may contribute little to the risk if they are rarely struck together or their outages overlap only briefly.

How often several terminals are struck together depends on how often they are latent together and on when the adversary chooses to strike. Stochastic Petri net models give the probability that an attack on protective devices or remote-controlled switches succeeds~\cite{bahrami2020reliability,bahrami2025stochastic}, and semi-Markov models estimate the mean time to compromise a substation~\cite{zhang2016inclusion} or help choose the interval between defensive actions~\cite{liu2021flipit}. In~\cite{bahrami2025stochastic}, attacks on two switches succeed or fail independently. An adversary, however, can wait until several terminals are latent and strike them together, so joint strikes can be more frequent than independence suggests. Among worst-case models, defender--attacker--defender models find the line outages that cause the largest load loss despite line hardening~\cite{yuan2014optimal,zhang2021multistage}, and distributionally robust models find, within a given set, the worst probability distribution of compromised or failed components~\cite{gao2025robust,huang2025riskaverse}. Neither type considers that the operator may detect infiltrations while the adversary waits, so neither shows how far the risk falls with faster detection.

How long outages overlap depends on the probability distributions of the recovery times. Few recoveries from cyberattacks have been recorded in enough detail to estimate these distributions, so existing studies assume a mean recovery time~\cite{zhang2016inclusion}, a fixed recovery time~\cite{qin2024risk}, or exponentially distributed recovery times~\cite{bahrami2020reliability}. The mean recovery time determines how long one outage lasts on average, but not how long several outages overlap. Suppose that terminals 5 and 9 in Fig.~\ref{fig:model}(a) are struck together and that each terminal needs 8~h on average to recover. If both terminals need exactly 8~h, the downstream customers lose supply for 8~h. If the two recovery times are independent and exponentially distributed, the first terminal recovers after 4~h on average, which halves the time without supply. For unknown distributions, distributionally robust Markov decision processes allow uncertain transition probabilities~\cite{yu2016distributionally}, but these probabilities depend only on the current state. To cover general recovery-time distributions, the state would also have to record how long each recovery has lasted, which makes the state space much larger.

Because the overlap depends on the recovery-time distributions, the order of two defense options by risk can change with these distributions even when the means are fixed. The operator therefore needs to know whether one option has the lower risk under all distributions with the given means and, if not, which option has the lower worst-case risk.

This paper derives certified intervals for the worst-case risk, i.e., the largest risk over all attack strategies and all distributions of independent recovery times with the given means. The adversary knows these distributions and observes the terminal states and how long each recovery has lasted, but cannot foresee when a recovery will end. Computing the worst-case risk directly is hard because the adversary can use all this information to choose when to strike. Two facts still limit the risk. First, in the long run, each terminal leaves the latent and struck states as often as it enters them, so infiltration and detection limit how often terminals are struck. Second, the mean recovery times limit how long outages overlap on average. This paper computes an upper bound from these two facts and a lower bound from feasible attack strategies.

The main contributions are as follows.
\begin{enumerate}
\item This paper derives a linear program (LP) that computes an upper bound on the worst-case risk, called the risk certificate. The LP combines the limits on strikes and outage overlap with the load loss computed by unbalanced three-phase power flow. The upper bound is tighter when recovery times are new better than used in expectation (NBUE), i.e., when the expected remaining recovery time never exceeds the mean.
\item This paper constructs a lower bound from batch strategies, which strike a set of latent terminals and wait until all recover. Across 13 scenarios, the largest relative gap between the bounds is about 1.3\% on the IEEE 123-node feeder with given means alone. On a 240-node system, the median relative gap falls from 10.2\% with given means alone to 3.5\% under NBUE recovery.
\item This paper proves that the lowest risk over all recovery-time distributions with the given means equals the risk of striking at every opportunity. The resulting test shows whether one defense option has a lower risk than another for all these distributions. In the IEEE 123-node base case, it orders 120 of 276 option pairs (43\%) and shows that the other 156 have no such order. In the 240-node base case, no pair has such an order, but a second test compares worst-case risks and orders 327 of 351 option pairs (93\%) under NBUE recovery. Assuming exponential recovery reverses 38 of these orderings and changes the best option from faster recovery to hardening of the same terminal.
\end{enumerate}

Section~II presents the model, Sections~III and~IV derive the bounds and tests, Section~V reports case studies, and Section~VI concludes the paper.

\section{From Terminal Outages to Load Loss and Risk}

\subsection{Load Loss After Reconfiguration}
Each terminal $i\in\N=\{1,\ldots,n\}$ controls a sectionalizing or tie switch $\sigma(i)$. Let $y_s=1$ for a closed switch $s$ and $0$ otherwise. A latent terminal is compromised but still operational. A strike opens its switch and blocks commands until recovery, so $y_{\sigma(i)}=0$ for each struck terminal $i\in A$. In Fig.~\ref{fig:model}(a), switch~5 opens and tie switch~9 cannot close, preventing load transfer to the downstream sections of Feeder~2.

Let $\mathcal{E}_\varphi(y)$ contain exactly the buses connected to the substation on phase $\varphi$. Each such bus $b$ receives its full load $P_b^\varphi$ on that phase. For demand $P_{\rm tot}$ and feasible set $\mathcal{Y}(A)$, served load and minimum load loss are
\begin{align}
P_{\rm srv}(y)&=\sum_{\varphi\in\{a,b,c\}}\sum_{b\in\mathcal{E}_\varphi(y)}P_b^\varphi,\\
F(A)&=P_{\rm tot}-\max_{y\in\mathcal{Y}(A)}P_{\rm srv}(y).
\label{eq:consequence}
\end{align}
In $\mathcal{Y}(A)$, struck switches are open, each energized phase is radial, and operating limits hold. The all-open configuration is assumed feasible, so $\mathcal{Y}(A)$ is nonempty. Each line $\ell$ retains its actual phases $\Phi_\ell$, including single- and two-phase laterals. For an energized line from $b_1$ to $b_2$ with phase impedance matrix $Z_\ell$ and an energized nonsource bus $b$, voltage drop and current balance satisfy
\begin{equation}
\begin{gathered}
V_{b_2}^{\Phi_\ell}=V_{b_1}^{\Phi_\ell}-Z_\ell I_\ell^{\Phi_\ell},\\
\sum_{\ell\in\mathcal L_b^{\rm in}(y)} I_\ell^\varphi
-\sum_{\ell\in\mathcal L_b^{\rm out}(y)} I_\ell^\varphi
=I_b^\varphi(V_b).
\end{gathered}
\label{eq:flowphysical}
\end{equation}
Here $\mathcal L_b^{\rm in}(y)$ and $\mathcal L_b^{\rm out}(y)$ include only closed branches carrying phase $\varphi$ into and out of bus $b$, respectively. The net current $I_b^\varphi(V_b)$ includes loads, capacitors, and shunts. Off-diagonal entries of $Z_\ell$ capture phase coupling. Load connections, regulator controls, and branch ratings follow the feeder data.

The model imposes $0.95\le |V_b^\varphi|\le1.05$~p.u. on each energized phase~\cite{ansi2020c84}. Where all three phases are energized, each voltage magnitude must lie within 3\% of the mean, i.e.,
\begin{equation}
\max_{\varphi}\big|\,|V_b^\varphi|-\bar V_b\big|\le0.03\bar V_b,
\qquad \bar V_b=\tfrac13\sum_{\varphi}|V_b^\varphi|.
\label{eq:unbalance}
\end{equation}
All specified ampacity limits apply. On the two main test systems, $F$ is obtained by solving the unbalanced flow of every radial configuration. Additional strikes can only restrict $\mathcal{Y}(A)$, so $F$ is nondecreasing, with $F(\emptyset)=0$ under normal supply.

\subsection{Terminal States and Observations}
All terminals start secure. Infiltration opportunities at terminal $i$ form a Poisson process of rate $a_i\ge0$ [Fig.~\ref{fig:model}(b)]. If the terminal is secure, an accepted opportunity makes it latent and starts a detection clock. The model represents randomized defense timing~\cite{liu2021flipit} by an exponential dwell time with rate $\delta_i>0$ and mean $1/\delta_i$. If detection precedes a strike, the terminal returns to the secure state.

Any nonempty subset of latent terminals can be struck simultaneously. In the base model, recoveries proceed in parallel. Section~V-E treats limited crews. For each struck terminal $i$, the recovery time is drawn at the strike from a distribution $G_i$ on $[0,\infty)$ with mean $0<m_i<\infty$. Recovery restores switch control and the secure state. Each scenario fixes $a_i$, $\delta_i$, and $m_i$. Opportunity processes are independent across terminals. Dwell and recovery times are mutually independent, including within a joint strike, and independent of the opportunity processes and the history at each draw.

The adversary knows $F$, the scenario parameters, and the recovery-time distributions $G=(G_i)_{i\in\N}$. It observes terminal states and elapsed times, but no future durations or recovery phases. At coincident events, an opportunity is accepted or declined before the strike decision, and recovery times are drawn last. Let $\Pi$ denote all non-anticipating strategies based on this observed history.

\subsection{Worst-Case Risk}
Let $\mathcal{G}(m)$ consist of all vectors $G$ of recovery-time distributions with means $m=(m_i)_{i\in\N}$. For $\pi\in\Pi$ and $G\in\mathcal{G}(m)$, let $A_t$ be the set of struck terminals at time $t$ [Fig.~\ref{fig:model}(c)]. The long-run average load loss and worst-case risk are
\begin{align}
R(\pi,G)&=\limsup_{T\to\infty}\frac1T\E\!\int_0^T F(A_t)\,\mathrm{d}t,
\label{eq:risk}\\
\Rw&=\sup_{G\in\mathcal{G}(m)}\sup_{\pi\in\Pi}R(\pi,G).
\label{eq:worst}
\end{align}
Multiplying $R(\pi,G)$ in MW by 8760~h gives annualized expected energy not supplied in MWh.

\section{Bounding Worst-Case Risk}

\subsection{Event Rates and Outage Time}
\begin{figure*}[!t]
\centering
\includegraphics[width=\textwidth]{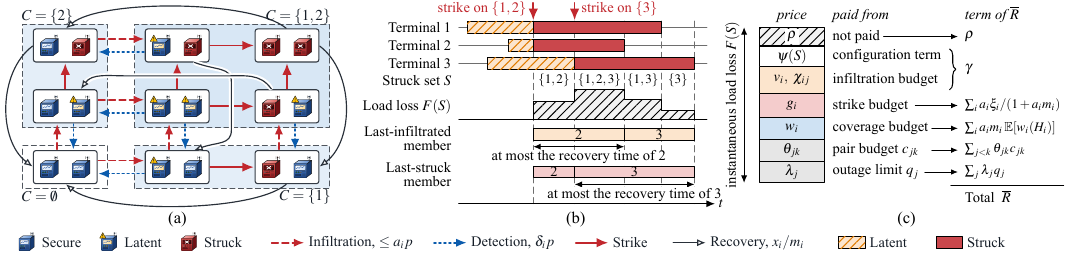}
\caption{Risk certificate. (a) Terminal 1 is on the left of each pair. Dashed boxes group configurations by compromised set $C$. The completion rate $x_i/m_i$ is aggregated over configurations. (b) Time assigned by infiltration and strike order. (c) Contributions to the upper bound.}
\label{fig:principle}
\end{figure*}

Let $C_t$ be the set of compromised terminals, both latent and struck. A strike changes $A_t$ but leaves $C_t$ unchanged [Fig.~\ref{fig:principle}(a)]. Infiltrations, detections, and recoveries change $C_t$. Although the configuration $(C_t,A_t)$ need not be Markov, its long-run event rates obey balance constraints.

For fixed $\pi,G$, divide expected occupation times and event counts by $T$. The resulting shares and rates are bounded because each strike or detection requires a fresh infiltration. Along horizons attaining the limsup in \eqref{eq:risk}, take a subsequence on which all these quantities converge.

Write $p(C,A)$ for the limiting time share of $(C,A)$ and $e_i(C,A),s_i(C,A)$ for infiltration and strike rates of $i$ from that configuration. Count simultaneous strikes in index order, updating $A$ after each. An intermediate configuration can therefore have a positive strike rate even if its time share is zero. Summing over $A\subseteq C\subseteq\N$ gives the strike rate $s_i=\sum_{C,A:\,i\in C\setminus A}s_i(C,A)$ and outage share $x_i=\sum_{C,A:\,i\in A}p(C,A)$.

\begin{lemma}\label{lem:flows}
For $i\notin C$, $e_i(C,A)\le a_i p(C,A)$. For $j\in C\setminus A$, detections of $j$ occur at rate $\delta_jp(C,A)$ from $(C,A)$. The total completion rate of $j$ is $s_j$, with
\begin{equation}
x_j=m_js_j\le q_j,\qquad q_j=\frac{a_jm_j}{1+a_jm_j}.
\label{eq:flow}
\end{equation}
\end{lemma}
Poisson opportunities bound accepted infiltrations, and the exponential clock gives the detection rate. Each strike precedes the draw of its recovery time, so Wald's identity~\cite{ross1996stochastic} gives $x_j=m_js_j$. Infiltration requires a secure terminal, hence $s_j\le a_j(1-x_j)$. Complete proofs are given in \Apps{app:bounds}{A}{app:nbue}{B}.

\subsection{How Long Can Outages Overlap?}
Two identical terminals show how such limits arise. Let load be lost only while both are struck, with $a=2$ per year, $m=8$~h, and a mean dwell time of 16~days. By \eqref{eq:flow}, each terminal is struck for at most 16~h per year. A joint outage is rarer still, because both terminals must be latent together or one must be infiltrated while the other is struck. Lemma~\ref{lem:charging} below limits joint outages to 2.27~h per year for every strategy and every recovery-time distribution with this mean. Striking whenever both terminals are latent already yields 2.22~h under deterministic recovery. With a mean dwell time of one day, the limit drops to 0.23~h. The certificate extends this reasoning from pairs to all sets of terminals by charging every instant of an outage to events whose rates are limited.

Whenever $A_t=S\ne\emptyset$, assign the instant to the most recent infiltration and, separately, the most recent strike among members of $S$. In Fig.~\ref{fig:principle}(b), the strike on terminal~3 shifts the second assignment from 2 to 3 while the first stays with 2.

Let $z_i(S),z'_i(S)$ be the limiting fractions of time assigned to $i$ in $S$ under these rules, taking a further subsequence if needed. Thus $\sum_{i\in S}z_i(S)=\sum_{i\in S}z'_i(S)$ equals the time share of $S$. Write $S+i=S\cup\{i\}$ and $S-i=S\setminus\{i\}$.

Prices charge the load loss to these events. They are the LP dual variables of the event budgets, and those of the balance equations form the potential $\Phi$ used later. The LP selects the prices with the smallest bound. The last infiltration pays $v_i$ and $w_i$, the last strike pays $g_i$, and $\chi_{ij}$ is paid for each companion $j$ in $S$. Let $v_i,w_i,g_i$ be monotone prices on subsets of $\N-i$, i.e., nonnegative and nondecreasing under inclusion. With $\chi_{ij}\ge0$, the two payments are
\begin{align}
D_i(S)&=v_i(S-i)+w_i(S-i)+\sum\nolimits_{j\in S-i}\chi_{ij},\nonumber\\
D'_i(S)&=g_i(S-i).
\label{eq:charges}
\end{align}
Expected duration bounds convert payments (MW) to budgets (MWh). Excluding $w_i$, those per infiltration and strike are
\begin{align}
B_i(C,A)&=m_iv_i(C)+\sum_{j\in A}m_i\chi_{ij}\nonumber\\
&\quad+\sum_{j\in C\setminus A}\min(m_i,m_j)\chi_{ij},\nonumber\\
J_i(A)&=m_i g_i(A).
\label{eq:budgets}
\end{align}
For $v_i$ and $\chi_{ij}$, the rate $e_i(C,A)$ weights the budget for each configuration. For $w_i$, the bound uses a random coverage set $H_i\subseteq\N-i$ that includes each $j$ independently with probability $r_j=1-\exp[-a_j(1/\delta_j+m_j)]$.

\begin{lemma}\label{lem:charging}
For every terminal $i$, the two assignments satisfy
\begin{align}
\sum_{S\ni i}z_i(S)D_i(S)&\le\sum_{C,A:\,i\notin C} e_i(C,A)B_i(C,A)\nonumber\\
&\quad+a_im_i\E[w_i(H_i)],\nonumber\\
\sum_{S\ni i}z'_i(S)D'_i(S)&\le\!\!\sum_{C,A:\,i\in C\setminus A}\!\!s_i(C,A)J_i(A).
\label{eq:payment}
\end{align}
For distinct $j,k$, the fraction of time both are struck is at most $c_{jk}=\min(q_j,q_k,\bar c_{jk})$, where
\begin{align}
\bar c_{jk}&=\frac{\kappa_{jk}\max(m_j,m_k)+a_km_kq_j+a_jm_jq_k}
 {1+a_jm_j+a_km_k},\nonumber\\
\kappa_{jk}&=\frac{a_ja_k[(a_k+\delta_j)^{-1}+(a_j+\delta_k)^{-1}]}
 {1+a_j/(a_k+\delta_j)+a_k/(a_j+\delta_k)}.
\label{eq:pair}
\end{align}
\end{lemma}
The event budgets rest on two observations. At the last infiltration, every other member of $S$ was already compromised and has remained so, hence $S-i\subseteq C$. The assigned time then lies within the ensuing recovery of $i$ and, for a companion $j$ still latent, within one later recovery of $j$, which gives $\min(m_i,m_j)$. At the last strike, $S-i\subseteq A$. For the coverage term, attaching dwell and recovery times to every opportunity, accepted or not, yields a superset of $C-i$ distributed as $H_i$~\cite{kingman1993poisson}. For a pair with joint outage share $X$, outages that begin after both terminals were latent together have rate at most $\kappa_{jk}$ by a renewal argument~\cite{ross1996stochastic}. In all other cases one terminal was infiltrated while the other was struck. Therefore
\[
 X\le\kappa_{jk}\max(m_j,m_k)+a_km_k(x_j-X)+a_jm_j(x_k-X),
\]
and \eqref{eq:flow} gives \eqref{eq:pair}.

\subsection{A Computable Upper Bound}
For each configuration, the numbers of entries and exits differ by at most one. Their limiting rates therefore agree. Weighting these balance equations by a potential $\Phi(C,A)$ gives zero average drift. Adding this drift to the loss accounts for transitions without solving for occupation probabilities.

Let $\psi(S)$ price the struck set, with $\Phi$ and $\psi$ real-valued and $\Phi(\emptyset,\emptyset)=\psi(\emptyset)=0$. Nonnegative $\lambda_j,\theta_{jk}$ price individual and joint outages. The last infiltration and the last strike in $S$ may involve different terminals. Minimizing the two payments separately gives the maximum uncovered loss [Fig.~\ref{fig:principle}(c)],
\begin{align}
\rho=\max_{S\ne\emptyset}\Big[&F(S)-\min_{i\in S}D_i(S)-\min_{i\in S}D'_i(S)\nonumber\\
&-\sum_{j\in S}\lambda_j-\sum_{\{j,k\}\subseteq S}\theta_{jk}-\psi(S)\Big]_+,
\label{eq:rho}
\end{align}
where $[z]_+=\max(z,0)$. Write $\Delta_e\Phi$ for the change at event $e$. Order simultaneous completions by index. Infiltration $I_i$ adds $i$ to $C$, detection $D_j^{\rm det}$ removes $j$ from $C$, strike $S_i$ adds $i$ to $A$, and recovery $R_j$ removes $j$ from both sets. Define
\begin{align}
\eta_j&=\max_{C,A:\,j\in A}\Delta_{R_j}\Phi,\nonumber\\
\xi_i&=\max_{C,A:\,i\in C\setminus A}[\Delta_{S_i}\Phi+J_i(A)]_+,\label{eq:xi}\\
\gamma&=\max_{C,A}\Big\{\sum_{i\notin C}a_i[\Delta_{I_i}\Phi+B_i(C,A)]_+\nonumber\\
&\qquad+\sum_{j\in C\setminus A}\delta_j\Delta_{D_j^{\rm det}}\Phi
 +\sum_{j\in A}\eta_j/m_j+\psi(A)\Big\}.
\label{eq:gamma}
\end{align}

\begin{theorem}\label{thm:certificate}
Under the model of Section~II, for bounded nonnegative $F$ with $F(\emptyset)=0$ and any prices satisfying the above conditions, $\Rw\le\Rup$, where
\begin{align}
\Rup={}&\gamma+\rho+\sum_i\frac{a_i\xi_i}{1+a_im_i}
+\sum_j\lambda_jq_j\nonumber\\
&+\sum_{j<k}\theta_{jk}c_{jk}+\sum_i a_im_i\E[w_i(H_i)].
\label{eq:certificate}
\end{align}
\end{theorem}
The proof starts from a pointwise inequality. If $i$ was infiltrated last and $i'$ was struck last in $S\ne\emptyset$, \eqref{eq:rho} gives
\begin{align}
F(S)\le{}&\rho+D_i(S)+D'_{i'}(S)+\psi(S)\nonumber\\
&+\sum_{j\in S}\lambda_j+\sum_{\{j,k\}\subseteq S}\theta_{jk}.
\label{eq:pointwise}
\end{align}
Averaging over time, Lemmas~\ref{lem:flows} and~\ref{lem:charging} replace the prices by the budgets in \eqref{eq:certificate}. Adding the zero average drift of $\Phi$ then groups the remaining terms by event. Strikes contribute at most $\sum_is_i\xi_i\le\sum_ia_i\xi_i/(1+a_im_i)$. Infiltrations, detections, completions, and $\psi$ contribute at most an average of the expression in braces in \eqref{eq:gamma}, which is at most $\gamma$ for every $\pi$ and $G$. Two choices of prices give simple bounds.

\begin{corollary}\label{cor:closed}
With only $\lambda_j$ nonzero and with only $w_i(T)=\max_{B\subseteq T}F(B+i)$ nonzero, respectively,
\begin{align}
\Rw&\le\Rup_{\rm m}=\min_{\lambda\ge0}\Big\{\sum_{j\in\N}\lambda_jq_j+\max_{S\subseteq\N}\Big[F(S)-\sum_{j\in S}\lambda_j\Big]\Big\},\nonumber\\
\Rw&\le\Rup_{\rm c}=\sum_{i\in\N}a_im_i\,\E\Big[\max_{B\subseteq H_i}F(B+i)\Big].
\label{eq:closed}
\end{align}
\end{corollary}
The marginal bound $\Rup_{\rm m}$ uses only the outage shares of single terminals and ignores detection. The coverage bound $\Rup_{\rm c}$ responds to detection through $H_i$ but omits the limits $q_j$. The optimized certificate combines both effects and is exact in the following case.

\begin{theorem}\label{thm:pair}
Let $n=2$, and let load loss $f$ occur only in a joint outage. If $m_1=m_2=m$, $a_i>0$, and $\delta_im\le1$, then
\begin{equation}
\Rw=\min\Rup=f\kappa_{12}m/(1+\kappa_{12}m).
\label{eq:pairexact}
\end{equation}
\end{theorem}
Striking whenever both are latent attains this risk under deterministic recovery, 2.22~h per year in the example.

Minimizing \eqref{eq:certificate} gives an LP. For each $S\ne\emptyset$, impose \eqref{eq:pointwise} for every $i'\in S$ with $D_i(S)$ replaced by a variable $h(S)$, where $h(S)\le D_i(S)$ for all $i\in S$. Auxiliary variables bound maxima and positive parts. The probabilities of $H_i$ are fixed, so the expectation is linear in $w_i$.

The restricted LP sets $\Phi(C,A)=\Phi(C)$ and $g_i=0$, so $\xi_i=0$ and the number of potential values falls from $3^n$ to $2^n$. For $j\in A$, it moves the excess $[m_i-m_j]_+\chi_{ij}$ outside the positive part in \eqref{eq:gamma}, using $[b+z]_+\le[b]_++z$ for $z\ge0$. The remaining positive part then depends on $C$ alone for each $i$. After enforcing the sign and monotonicity constraints, each bound is recomputed over all configurations. Theorem~\ref{thm:certificate} applies even to suboptimal feasible prices. When both LPs are used, the smaller bound is reported, capped by $\max_S F(S)$.

\subsection{Using Information on Remaining Recovery Time}
A recovery time $U_j$ is new better than used in expectation (NBUE) if $\E[U_j-t\mid U_j>t]\le m_j$ for all $t\ge0$ with $\Prob(U_j>t)>0$~\cite{barlow1975statistical}. Deterministic and exponential recovery satisfy this condition. Mixtures of short and long recoveries may violate it. Let $\mathcal G_{\rm N}(m)$ be the NBUE subclass of $\mathcal G(m)$. For $\emptyset\ne Q\subseteq\N-i$, set $\tau_i(Q)=\min_{j\in Q+i}m_j$.

NBUE recovery allows payments for whole sets of companions. For nonnegative subset prices $c_i,c'_i$, add to $D_i(S)$ and $D'_i(S)$ the sums of $c_i(Q)$ and $c'_i(Q)$, respectively, over $\emptyset\ne Q\subseteq S-i$. The budgets per infiltration and strike become
\begin{align}
B_i^{\rm N}(C,A)&=m_iv_i(C)+\sum_{j\in C}\min(m_i,m_j)\chi_{ij}\nonumber\\
&\quad+\sum_{\emptyset\ne Q\subseteq C}\tau_i(Q)c_i(Q),\nonumber\\
J_i^{\rm N}(A)&=m_i[g_i(A)+\beta_i(A)]+\sum_{\emptyset\ne Q\subseteq A}\tau_i(Q)c'_i(Q)\nonumber\\
&\quad+\sum_{j\in A}m_j[\beta_j(A-j+i)-\beta_j(A-j)],
\label{eq:nbuebudgets}
\end{align}
where the monotone price $\beta_j(A-j)$ applies per unit of remaining recovery time at $j$.

\begin{theorem}\label{thm:nbue}
Under the assumptions of Theorem~\ref{thm:certificate},
\begin{equation}
\sup_{G\in\mathcal G_{\rm N}(m)}\sup_{\pi\in\Pi}R(\pi,G)\le\Rup_{\rm N},
\label{eq:nbue}
\end{equation}
where $\Rup_{\rm N}$ is \eqref{eq:certificate} with the extended payments in \eqref{eq:rho}, with $B_i^{\rm N}$ and $J_i^{\rm N}$ in place of $B_i$ and $J_i$, and with $\sum_{j\in A}\beta_j(A-j)$ subtracted inside the maximum in \eqref{eq:gamma}.
\end{theorem}
The additional prices are valid because a recovery of $j$ in progress at any observed event has an expected remaining time of at most $m_j$ under NBUE, whatever the adversary has observed. Time charged to $Q+i$ lies within one remaining or subsequent recovery of every member, so its expectation is at most $\tau_i(Q)$. The prices $\beta_j$ enter through the potential $\Phi+\sum_{j\in A}\beta_j(A-j)u_j$, where $u_j$ is the remaining recovery time. Its average drift also vanishes.

With the new prices set to zero, only the coefficients of $\chi_{ij}$ change, and none increases, so the optimized NBUE bound never exceeds the mean-only bound.

Both theorems also hold for other dwell times if $\Phi(C-j,A)\le\Phi(C,A)$ whenever $j\in C\setminus A$ and the detection rate is at least $\delta_j$ at every age of a compromise, as with continuous monitoring plus scheduled inspections \App{app:nbue}{B}.

\subsection{Large Networks}
The LPs store a price for every configuration or compromised set. Structured prices avoid this growth. With real $d_r,\phi_j$, nonnegative $\nu_{ij}$, and nonnegative nondecreasing $\bar v_i$, set
\begin{align}
\Phi(C)&=\sum_{r=0}^{|C|-1}d_r+\sum_{j\in C}\phi_j,\nonumber\\
v_i(T)&=\bar v_i(|T|)+\sum_{j\in T}\nu_{ij},
\label{eq:structured}
\end{align}
and let $w_i$ have the form of $v_i$. The number of prices is then polynomial in $n$, and sorting the terminals bounds all price terms in \eqref{eq:rho}--\eqref{eq:gamma}. In \eqref{eq:rho}, $F(S)$ is computed for small sets and bounded for larger ones by the losses of separately supplied feeder blocks \App{app:urban}{D}. If it matters which terminals are struck, the loss is split among overlapping groups.

\begin{proposition}\label{prop:cover}
Let $B_1,\ldots,B_p\subseteq\N$, and let $F_b\ge0$ with $F_b(\emptyset)=0$ be functions on the subsets of $B_b$ such that
\begin{equation}
F(S)\le\sum_{b=1}^{p}F_b(S\cap B_b)\qquad\text{for all }S\subseteq\N.
\label{eq:cover}
\end{equation}
If $\Rup_b$ is the bound of Theorem~\ref{thm:certificate} for the terminals in $B_b$ with load loss $F_b$, then $\Rw\le\sum_{b=1}^{p}\Rup_b$.
\end{proposition}
Theorem~\ref{thm:certificate} applies to each group because observing the other terminals changes neither the opportunity and detection rates nor the mean recovery times within it. Clusters whose losses add satisfy \eqref{eq:cover} with equality.

\section{Lower Bounds and Defense Comparisons}

\subsection{Lower Bounds From Feasible Strategies}
One admissible pair $(\pi,G)$ suffices to bound \eqref{eq:worst} from below. After a joint strike, deterministic recovery, which is NBUE, maximizes the expected time to first recovery.

A batch strategy accepts every infiltration opportunity. When no recovery is in progress, it can wait at zero loss for the next infiltration or detection. Alternatively, it can strike a nonempty subset $B$ of the latent set $L$ and wait until all members recover. Under deterministic recovery, the batch lasts $T_B=\max_{i\in B}m_i$ and the energy not supplied is
\begin{equation}
E(B)=\int_0^{T_B}F(\{i\in B:m_i>t\})\,\mathrm{d}t.
\label{eq:batch}
\end{equation}
Without further strikes, an initially secure terminal is latent at time $t$ with probability $a_i(1-e^{-(a_i+\delta_i)t})/(a_i+\delta_i)$, which determines the distribution of the next latent set. The resulting semi-Markov decision process has at most $2^n$ states. Uniformized value iteration~\cite{puterman1994markov} gives a batch strategy and a lower bound $\Rlo_{\rm b}$ on its risk \App{app:bounds}{A}.

For exponential and Erlang recovery, finite Markov chains evaluate strategies that do not observe recovery phases. For unequal means, the mean-only analysis additionally tests two-valued recovery times, equal to $b_j$ with probability $m_j/b_j$ and zero otherwise \App{app:bounds}{A}. Taking the largest computed lower bound in each class gives $\Rlo$ for given means and $\Rlo_{\rm N}$ for NBUE recovery, with $\Rlo_{\rm b}\le\Rlo_{\rm N}\le\Rlo$.

\subsection{Certified Comparisons of Defense Options}
Protect (P, hardening) lowers $a_i$, Detect (D) raises $\delta_i$, and Recover (R) lowers $m_i$. An option $x$ may combine measures at several terminals, e.g., in portfolios of equal cost. Let $R(G)=\sup_{\pi\in\Pi}R(\pi,G)$, and let superscript $x$ denote option~$x$, e.g., $R^{\star,x}=\sup_{G\in\mathcal G(m^x)}R^x(G)$.

Immediate strikes at every opportunity give a lower bound $I$ valid for each $G$. Each terminal then alternates independently between secure and struck, and its outage probability converges to $q_j$ in \eqref{eq:flow}~\cite{ross1996stochastic}. Thus
\begin{equation}
I=\sum_{S\subseteq\N}F(S)\prod_{j\in S}q_j\prod_{j\notin S}(1-q_j).
\label{eq:independent}
\end{equation}
No larger bound holds for all $G$, because waiting gains little when most recoveries end at once and a few last long.
\begin{theorem}\label{thm:infimum}
If $F$ is nondecreasing, then $\inf_{G\in\mathcal G(m)}R(G)=I$.
\end{theorem}
\begin{IEEEproof}
For $0<\alpha\le1$, let recovery times at $i$ be zero with probability $1-\alpha$ and exponential with mean $m_i/\alpha$ otherwise, which keeps the mean $m_i$. Mark each infiltration opportunity with probability $\alpha$, hidden from the adversary. A strike on $i$ causes a nonzero outage if the opportunity that made $i$ latent is marked, and this outage ends at the next tick of a hidden Poisson clock of rate $\alpha/m_i$. Given the observed history, recovery times still follow $G$, so the risk of every strategy is unchanged. Let $\hat A_t$ be the set of terminals whose latest mark or tick is a mark. It contains each $i$ independently with limiting probability $\alpha a_i/(\alpha a_i+\alpha/m_i)=q_i$, so the long-run average of $\E[F(\hat A_t)]$ is $I$. A struck terminal $i$ is outside $\hat A_t$ only if its clock ticked while it was latent. It is latent for at most a share $a_i/(a_i+\delta_i)$ of the time, so such ticks have a rate of at most $(\alpha/m_i)a_i/(a_i+\delta_i)$, and the next outage has mean $m_i$. As $F$ is nondecreasing, $F(A_t)\le F(\hat A_t)+\sum_{i\in A_t\setminus\hat A_t}M_i$ with $M_i=\max_{S\subseteq\N-i}[F(S+i)-F(S)]$. Hence every $\pi$ satisfies
\begin{equation}
R(\pi,G)\le I+\alpha\sum\nolimits_{i\in\N}a_iM_i/(a_i+\delta_i).
\label{eq:infimum}
\end{equation}
Since $I$ is a lower bound for every $G$, letting $\alpha\to0$ proves the claim.
\end{IEEEproof}
\begin{proposition}\label{prop:comparison}
For options $x,y$, the following tests are valid.
\begin{enumerate}
\item \emph{All-distribution dominance.} If $\Rup^x<I^y$, then $R^x(G)<R^y(G')$ for every $G\in\mathcal G(m^x)$ and $G'\in\mathcal G(m^y)$. If $\Rlo^x>I^y$, some such $G$ and $G'$ reverse this inequality.
\item \emph{Worst-case ordering.} If $\Rup^x<\Rlo^y$, then $R^{\star,x}<R^{\star,y}$. For NBUE recovery, $\Rup_{\rm N}^x<\Rlo_{\rm N}^y$ suffices. The stronger test $\Rup_{\rm N}^x<\Rlo_{\rm b}^y$ also orders risks under deterministic recovery.
\end{enumerate}
\end{proposition}
Each certified order chains the upper bound of $x$ with a lower bound of $y$, e.g., $R^x(G)\le\Rup^x<I^y\le R^y(G')$. By Theorem~\ref{thm:infimum}, test~1 is inconclusive only if $\Rlo^x\le I^y\le\Rup^x$.

\section{Case Studies}

\subsection{Test Systems and Scenarios}
\begin{figure*}[!t]
\centering
\includegraphics[width=\textwidth]{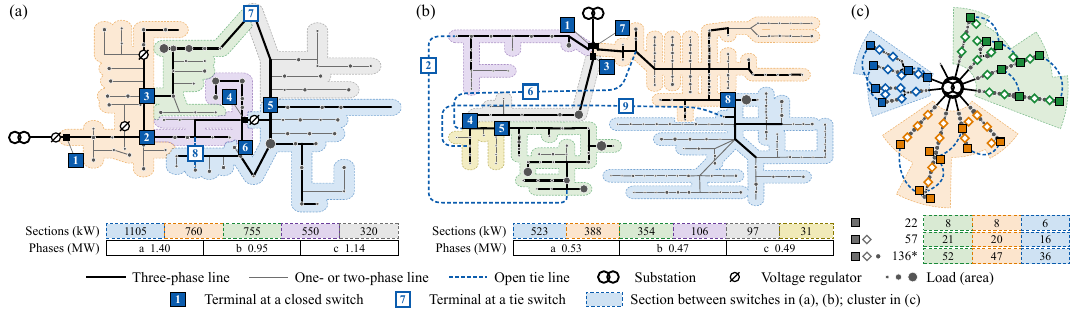}
\caption{Test systems. (a) IEEE 123-node feeder. (b) 240-node system (annual mean loads shown). Rows give loads by section (map colors) and phase. (c) Urban network. Deployments cover squares (22 terminals), squares and diamonds (57), or all stations (136). Counts are by cluster. The asterisk denotes one terminal outside the clusters that causes no load loss. Cell widths do not encode magnitude.}
\label{fig:topology}
\end{figure*}

The IEEE 123-node feeder~\cite{kersting2001radial} has eight switches, including two tie switches (one single-phase). The 240-node system~\cite{bu2019timeseries} has nine, including three tie switches [Fig.~\ref{fig:topology}(a), (b)]. OpenDSS~\cite{dugan2011opendss} evaluates both systems. The IEEE 123-node feeder uses a 3.49-MW load snapshot and the regulator settings distributed with OpenDSS. For each struck set on the 240-node system, $F$ averages 8760 hourly load losses after reconfiguration. An urban network~\cite{meinecke2020simbench}, evaluated with a balanced linear power flow, tests scalability.

On the IEEE 123-node feeder, only 84 of 106 phase-radial configurations with the feeder-head switch closed satisfy the operating limits. An outage of terminal~1 alone interrupts supply to the entire feeder. On the 240-node system, all 415 radial configurations are feasible. No single terminal outage causes load loss, but 5 of 36 pairs and 41 of 84 triples do.

\begin{table}[!t]
\caption{Threat Scenarios for Both Main Systems}
\label{tab:scenarios}
\centering
\begin{tabular}{@{}cccc@{}}
\toprule
Scenario & $a_i$ (per year) & $m_i$ (h) & $1/\delta_i$ (days)\\
\midrule
1--6 & 2 & 8 & $1/3$, 1, 16, 23, 56, 180\\
7 & 0.5 & 8 & 16\\
8--10 & 2 & 24 & 1, 16, 56\\
11 & 8 & 24 & 16\\
12 & 1.5--3.7 & 8--19 & 16\\
13 & 2 & 4 or 24 & 16\\
\bottomrule
\end{tabular}
\end{table}

Scenarios 1--6 vary the mean dwell time (Table~\ref{tab:scenarios}). Scenario~3 (the base case) uses the 2022 global median of 16~days~\cite[p.~2]{mtrends2024} as the mean. Scenario~4 uses it as the median, giving a mean of $16/\ln 2$ days. Scenarios 7--11 vary common parameters. Scenario~12 varies $a_i$ and $m_i$ by terminal. In Scenario~13, $m_i$ is 24~h for terminals controlling tie switches and 4~h otherwise. Values of $a_i$ and $m_i$ are illustrative.

\begin{table}[t]
\caption{Upper-to-Lower Ratios and 240-Node Risk Intervals (MWh/Year) With Means Alone (M) and NBUE Recovery (N)}
\label{tab:classes}
\centering
\setlength{\tabcolsep}{2.5pt}
\begin{tabular}{@{}crrcrcr@{}}
\toprule
 & \multicolumn{2}{c}{IEEE 123-node} & \multicolumn{2}{c}{240-node (M)} & \multicolumn{2}{c}{240-node (N)}\\
\cmidrule(lr){2-3}\cmidrule(lr){4-5}\cmidrule(l){6-7}
Sc. & M & N & Interval & Ratio & Interval & Ratio\\
\midrule
1 & 1.002 & 1.002 & [0.0906, 0.0963] & 1.062 & [0.0906, 0.0935] & 1.031\\
2 & 1.001 & 1.001 & [0.276, 0.291] & 1.056 & [0.276, 0.289] & 1.046\\
3 & 1.001 & 1.001 & [4.89, 5.12] & 1.046 & [4.89, 4.96] & 1.013\\
4 & 1.001 & 1.001 & [6.92, 7.34] & 1.061 & [6.92, 7.01] & 1.014\\
5 & 1.001 & 1.001 & [13.77, 15.35] & 1.114 & [13.77, 14.25] & 1.035\\
6 & 1.002 & 1.001 & [22.77, 25.72] & 1.129 & [22.77, 24.24] & 1.064\\
7 & 1.000 & 1.000 & [0.290, 0.294] & 1.012 & [0.290, 0.292] & 1.006\\
8 & 1.007 & 1.007 & [0.828, 0.912] & 1.102 & [0.828, 0.879] & 1.062\\
9 & 1.003 & 1.003 & [14.67, 15.71] & 1.071 & [14.67, 15.14] & 1.032\\
10 & 1.003 & 1.002 & [41.24, 46.61] & 1.130 & [41.24, 43.22] & 1.048\\
11 & 1.013 & 1.010 & [177.4, 213.6] & 1.204 & [177.4, 195.6] & 1.103\\
12 & 1.008 & 1.004 & [10.86, 13.83] & 1.273 & [10.70, 11.21] & 1.048\\
13 & 1.009 & 1.001 & [2.45, 4.15] & 1.698 & [2.45, 2.51] & 1.026\\
\bottomrule
\end{tabular}
\par\smallskip
\begin{minipage}{\columnwidth}\footnotesize
Only M tests the two-valued recovery times of Section~IV-A. The NBUE upper bound is capped by $\Rup$. Ratios use unrounded endpoints, so 1.000 can mask a small positive relative gap.
\end{minipage}
\end{table}

With HiGHS~1.15~\cite{huangfu2018parallelizing} on an Intel Core Ultra 9 285H, the restricted LP takes 6 and 30~s in the IEEE 123-node and 240-node base cases, about 12 and 22 times faster than the full LP (71 and 659~s). On the 240-node system, it has 8{,}080 variables and 45{,}027 constraints instead of 86{,}811 and 229{,}086.

\subsection{Tightness of the Risk Intervals}
\begin{figure*}[!t]
\centering
\includegraphics[width=\textwidth,trim=0 3.5pt 0 1pt,clip]{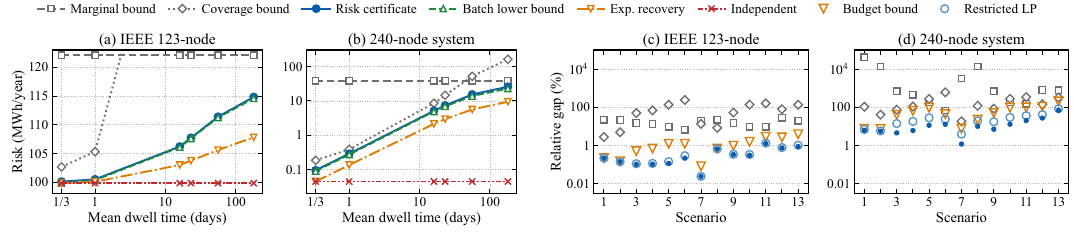}
\caption{(a), (b) Risk versus mean dwell time in Scenarios 1--6. In (a), the coverage bound exceeds 123~MWh/year in Scenarios 3--6. (c), (d) Relative gaps between the upper bounds and the mean-only lower bound in Table~\ref{tab:classes} across all 13 scenarios. Panels (b)--(d) use logarithmic vertical axes.}
\label{fig:interval}
\end{figure*}

The relative gap is the upper-to-lower ratio minus one. With means alone, the largest relative gap across 13 scenarios is only about 1.3\% on the IEEE 123-node feeder [Fig.~\ref{fig:interval}(c)], where single outages already cause load loss. On the 240-node system, where outages must overlap, the median relative gap falls from 10.2\% with means alone to 3.5\% under NBUE recovery, for which the maximum is 10.3\% (Table~\ref{tab:classes}).

On the 240-node system, the risk certificate is 14.6\%--60.2\% below the smaller of the marginal and coverage bounds in Corollary~\ref{cor:closed}. These two have median relative gaps of 685\% and 119\%, and the budget bound, which does not enforce balance for each configuration, has 50.3\% [Fig.~\ref{fig:interval}(d)].

Each part of the LP tightens the bound. In Scenario~13, which has the largest relative gap on the 240-node system with means alone, the budget bound is 7.48~MWh/year. Enforcing balance for each compromised set $C$ gives 4.52, or 5.72 without the companion prices $\chi_{ij}$. Enforcing it for each configuration $(C,A)$ gives 4.15. Under NBUE recovery, a terminal with a 4-h mean has at most 4~h of expected recovery time remaining when a tie-switch terminal with a 24-h mean is struck. This limits the overlap, and the upper bound falls to 2.51~MWh/year, a relative gap of 2.6\%.

All 2057 exact finite-state evaluations, including those with observable recovery phases, satisfy the corresponding upper bounds. In 1690 simulations, no risk estimate exceeded its upper bound beyond sampling error \App{app:data}{E}.

\subsection{What Drives the Risk}
\begin{figure}[!t]
\centering
\includegraphics[width=\columnwidth,trim=0 3.5pt 0 2.5pt,clip]{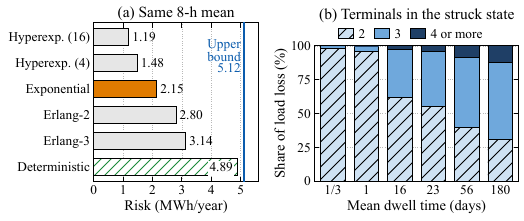}
\caption{240-node system. (a) Base case with an 8-h mean recovery time. The green bar shows the batch lower bound and the orange bar the optimum under exponential recovery. Only the four gray bars assume observable recovery phases. The vertical line marks the risk certificate. (b) Shares of load loss by the number of struck terminals under the batch strategy that attains the lower bound in Scenarios 1--6.}
\label{fig:laws}
\end{figure}

\emph{Detection speed.} Faster detection helps most where outages must overlap. On the 240-node system, reducing the mean dwell time from 180~days to one day shifts the risk interval from $[22.77,25.72]$ to $[0.276,0.291]$~MWh/year [Fig.~\ref{fig:interval}(b)], a reduction of more than 98\%, because fewer terminals are latent together. Immediate strikes give only $I=0.0452$~MWh/year, less than 1\% of base-case worst-case risk, so nearly all risk comes from waiting. Under the batch strategy that attains the lower bound, pairs account for 98\% of load loss at an 8-h mean dwell time and sets of three or more for 69\% at 180~days [Fig.~\ref{fig:laws}(b)]. On the IEEE 123-node feeder, immediate strikes give $I=99.85$~MWh/year at every dwell time, at least 86\% of worst-case risk, so the same change reduces this risk by only about 12\% [Fig.~\ref{fig:interval}(a)].

\emph{Infiltration and recovery.} When the infiltration opportunity rate rises from 0.5 to 2 per year (Scenarios~7 and~3), worst-case risk rises by a factor of about four on the IEEE 123-node feeder and at least 16 on the 240-node system, where load loss requires two or more infiltrations. When the mean recovery time rises from 8 to 24~h (Scenarios~3~and~9), worst-case risk about triples on both systems because outages and their overlaps last longer.

\emph{Recovery-time distributions.} Assuming exponential recovery understates worst-case risk by at least 56\% in the 240-node base case. A finite Markov decision process~\cite{puterman1994markov} gives an optimal risk of 2.15~MWh/year under exponential recovery [Fig.~\ref{fig:laws}(a)]. The batch lower bound under deterministic recovery with the same 8-h mean is 4.89~MWh/year (relative gap 4.6\%). This bound is higher because terminals struck together also recover together. The understatement is at least 37\% in every scenario and 58.6\% at a mean dwell time of 180~days.

\begin{table}[!t]
\caption{Risk Estimates and Mean-Only Bounds for Three Mean Dwell Times (MWh/Year)}
\label{tab:static}
\centering
\setlength{\tabcolsep}{3.4pt}
\begin{tabular}{@{}lrrrrrr@{}}
\toprule
 & \multicolumn{3}{c}{IEEE 123-node} & \multicolumn{3}{c}{240-node}\\
\cmidrule(lr){2-4}\cmidrule(l){5-7}
Mean dwell time (days) & 1 & 16 & 180 & 1 & 16 & 180\\
\midrule
Independent model \eqref{eq:independent} & 99.8 & 99.8 & 99.8 & 0.045 & 0.045 & 0.045\\
Moment set~\cite{huang2025riskaverse}, $k=2$ & 82.2 & 82.2 & 82.2 & 8.34 & 8.34 & 8.34\\
Moment set~\cite{huang2025riskaverse}, $k=4$ & 117.0 & 117.0 & 117.0 & 28.10 & 28.10 & 28.10\\
Wasserstein ball~\cite{gao2025robust} & 139.6 & 139.6 & 139.6 & 9.82 & 9.82 & 9.82\\
KL ball~\cite{dong2026interpretable} & 193.2 & 193.2 & 193.2 & 4.40 & 4.40 & 4.40\\
Exponential recovery~\cite{puterman1994markov} & 100.1 & 103.0 & 107.8 & 0.136 & 2.15 & 9.41\\
\midrule
Certified lower bound & 100.4 & 106.1 & 114.6 & 0.276 & 4.89 & 22.77\\
Certified upper bound & 100.5 & 106.2 & 114.8 & 0.291 & 5.12 & 25.72\\
\bottomrule
\end{tabular}
\end{table}

\emph{Static uncertainty sets.} Static sets of outage distributions do not respond to detection because $\delta_i$ does not enter $q_i$ (Table~\ref{tab:static}). Expected load loss is maximized over three recent sets. The moment set~\cite{huang2025riskaverse} limits marginal probabilities to $q_j$, joint outages to $k$ terminals, and the expected number of outages to the sum of the $k$ largest $q_j$. The Wasserstein and Kullback--Leibler (KL) balls are centered on the independent model and calibrated at 95\% confidence for $10^5$ samples. The Wasserstein radius~\cite{gao2025robust} is the 95th percentile of empirical distances from the center under Hamming cost, and the KL radius uses a chi-square quantile~\cite{dong2026interpretable}. On the 240-node system, the $k=2$ moment estimate is 29 times the certified upper bound at one day and 63\% below the certified lower bound at 180~days. The mean-only relative gap is at most 13\% in all three scenarios.

\emph{Power flow.} Table~\ref{tab:phase} compares unbalanced three-phase power flow with two approximations~\cite{gan2014convex,maleki2026distribution} at the same pre-outage regulator taps. The single-phase equivalent averages loads and taps, treats all switches as three-phase, and omits \eqref{eq:unbalance}.
\begin{table}[!t]
\caption{IEEE 123-Node Restoration and Base-Case Risk at Fixed Taps}
\label{tab:phase}
\centering
\setlength{\tabcolsep}{3.4pt}
\begin{tabular}{@{}lccc@{}}
\toprule
 & Single-phase & Linear & Unbalanced\\
 & equivalent & three-phase & three-phase\\
\midrule
Feasible radial configurations & 98 & 80 & 84\\
Risk interval (MWh/year) & [82.6, 82.9] & [108.1, 108.3] & [107.1, 107.3]\\
$F(\{i\})$, $i=2,3,4$ (kW) & 550, 0, 550 & 1655, 0, 1105 & 1655, 0, 1105\\
\bottomrule
\end{tabular}
\end{table}
After an outage of terminal 2, 3, or 4, full load transfer through tie switch~7 would extend the longest supply path from 24 to 32 branches. All models allow it only for terminal~3. For terminals~2 and~4, the single-phase equivalent restores all but 550~kW, overlooking phase~$a$ voltages below 0.95~p.u. It understates risk by about 23\%, whereas the lossless linear model errs by 1\%. With automatic regulator control, as elsewhere in this paper, all models agree, but at 130\% load the single-phase equivalent understates risk by about 14\%.

\subsection{Defense Priorities}
\begin{figure*}[!t]
\centering
\includegraphics[width=\textwidth,trim=0 4.5pt 0 2.5pt,clip]{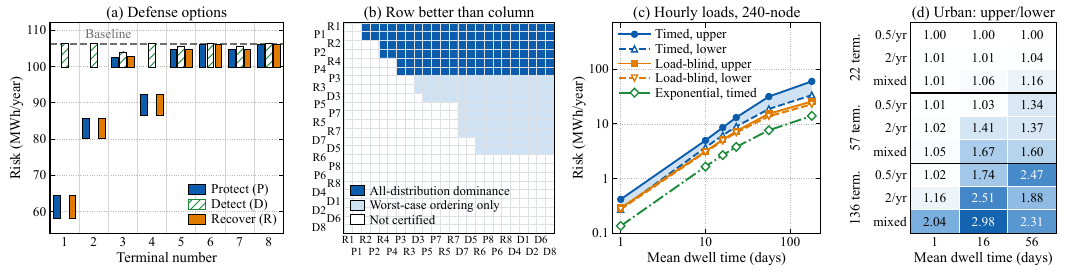}
\caption{(a), (b) IEEE 123-node base case. Bars span $I$ to the restricted LP upper bound. Each cell indicates whether the row option has lower risk than the column option. (c) Risk intervals with hourly loads on the 240-node system ($a_i=2$ per year, $m_i=8$~h). (d) Upper-to-lower ratios for the urban network. Here $m_i=8$~h except in mixed rows, where $a_i$ and $m_i$ vary by terminal as in Scenario~12.}
\label{fig:options}
\end{figure*}

At terminal $i$, Protect (P$i$) reduces $a_i$ by 75\%, Detect (D$i$) quadruples $\delta_i$, and Recover (R$i$) reduces $m_i$ by 75\%. The baseline has no additional defense. The IEEE 123-node feeder has 24 options and the 240-node system has 27.

\emph{IEEE 123-node feeder.} Over 40\% of the pairs can be ordered without knowing the distributions. Proposition~\ref{prop:comparison} certifies all-distribution dominance for 120 of 276 pairs and rules it out in both directions for the other 156 (Table~\ref{tab:orderings}), so none remains open. At the fixed taps of Table~\ref{tab:phase}, dominance is certified for 116 pairs, but for only 78 with the single-phase equivalent. At 120\% load with these taps, the linear and unbalanced models certify opposite orders for 12 pairs, but for none with automatic control at any of the eight load levels tested \App{app:data}{E}. The upper bound for hardening terminal~4 (P4) is 92.24~MWh/year, below the lower bound $I=99.76$~MWh/year for hardening terminal~3 (P3) [Fig.~\ref{fig:options}(a)], so P4 has lower risk for every admissible pair of distributions. Terminal hardening (P1) and faster recovery (R1) at terminal~1, whose outage interrupts the entire feeder, reduce the upper bound most, from 106.22 to 64.44~MWh/year each.

The worst-case ordering test certifies 109 more pairs [Fig.~\ref{fig:options}(b)], 229 in total. The upper bound for R3 (102.64) exceeds $I$ for D7 (99.85) but is below the batch lower bound for D7 (105.29~MWh/year), so R3 has lower worst-case risk.

\begin{table}[!t]
\caption{Base-Case Defense Comparisons by Unordered Option Pair}
\label{tab:orderings}
\centering
\setlength{\tabcolsep}{2.7pt}
\begin{tabular}{@{}lccccc@{}}
\toprule
& & \multicolumn{2}{c}{All-distribution dominance} & \multicolumn{2}{c}{Worst-case ordering}\\
\cmidrule(lr){3-4}\cmidrule(l){5-6}
System & Pairs & Certified & Ruled out & Means alone & NBUE\\
\midrule
IEEE 123-node & 276 & 120 (43\%) & 156 (57\%) & 229 (83\%) & 238 (86\%)\\
240-node & 351 & 0 (0\%) & 351 (100\%) & 184 (52\%) & 327 (93\%)\\
\bottomrule
\end{tabular}
\end{table}

\begin{figure}[!t]
\centering
\includegraphics[width=\columnwidth,trim=0 3.5pt 0 2.5pt,clip]{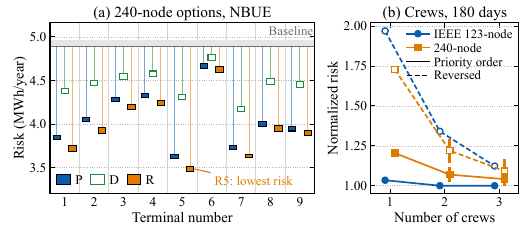}
\caption{(a) Certified risk intervals for the 27 defense options in the 240-node base case under NBUE recovery. The gray band shows the baseline interval. (b) Risk intervals with one to three crews at a mean dwell time of 180~days, normalized by the lower bound for parallel recovery. The priority order ranks terminals by average marginal load loss.}
\label{fig:priority}
\end{figure}

\emph{240-node system.} All-distribution dominance is ruled out for all 351 pairs, but the bounds still certify worst-case ordering for 184 pairs with means alone and 327 under NBUE recovery. In the latter case, faster recovery at terminal~5 (R5) ranks first [Fig.~\ref{fig:priority}(a)]. Its upper bound of 3.51~MWh/year is below the lower bounds for all 26 other options (at least 3.60~MWh/year), and R5 reduces worst-case risk by at least 28\% relative to the baseline. It shortens the overlap in two of the three terminal pairs with the largest load losses, $\{1,5\}$ and $\{2,5\}$. Under NBUE recovery, both Protect and Recover yield lower worst-case risk than Detect at all nine terminals.

Of the 327 orderings, 307 hold when the upper bound for the better option must be at least 1\% below the lower bound for the other option. At a 5\% margin, 224 hold. All 327 orderings hold under deterministic recovery, whereas an operator who assumes exponential recovery would reverse 38 of them. With the same means, the best option would then be hardening terminal~5 (P5), with 1.53~MWh/year against 1.61 for R5. Under this assumption, faster recovery cuts risk by a smaller percentage than under deterministic recovery at all nine terminals: for two terminals struck together, reducing one mean from 8 to 2~h shortens the expected overlap by 60\% instead of 75\%.

\emph{Common distribution.} All-distribution dominance allows each option its own distribution, but orders also change when all options share one, scaled by the means. Tests cover deterministic recovery and the distributions in the proof of Theorem~\ref{thm:infimum} with $0.02\le\alpha\le1$. On the 240-node system, at least 83 of 351 pairs change order, 55 of them by over 1\% and 0.01~MWh/year in both directions. On the IEEE 123-node feeder, 16 of 276 pairs do, by under 0.7\% \App{app:data}{E}.

\subsection{Extensions}
\label{sec:extensions}
Full derivations and results appear in \AppsTo{app:crew}{C}{app:data}{E}.

\emph{Hourly loads.} Load on the 240-node system ranges from 0.68 to 3.53~MW, so timed strikes increase risk. Timed strategies use the hour of the year, whereas load-blind ones ignore it. For $m_i=8$~h and mean dwell times of at least 10~days, the lower bound for timed strikes exceeds the load-blind upper bound by at least 17.6\% [Fig.~\ref{fig:options}(c)]. Across 18 cases, the largest upper-to-lower ratio for timed strikes is 2.16.

\emph{Urban network.} Load losses add across clusters of 52, 47, and 36 terminals [Fig.~\ref{fig:topology}(c)]. For 57 terminals, Proposition~\ref{prop:cover} uses overlapping groups. The LPs for all nine cases with 136 terminals take 37~min on seven parallel processes. For a one-day mean dwell time and $a_i=2$ per year, the interval is $[822.8,951.0]$~MWh/year [Fig.~\ref{fig:options}(d)]. Upper-to-lower ratios reach 1.16, 1.67, and 2.98 for 22, 57, and 136 terminals.

\emph{Crew availability.} With limited crews, an outage includes waiting time, so priority matters. With NBUE recovery work and fixed priorities, the median upper-to-lower ratio over 18 cases with one to three crews is 1.003. On the 240-node system, one crew increases worst-case risk over parallel recovery by at least 8.2\% at a mean dwell time of 16~days and 12.9\% at 180~days. At 180~days with one crew, reversing the priority order multiplies it by at least 1.42 on the 240-node system and 1.90 on the IEEE 123-node feeder [Fig.~\ref{fig:priority}(b)].

\emph{Detection process.} Assuming only a detection rate of at least $\delta_i$ at every age (Section~III-D) increases the upper bound by at most 0.004\%.

\section{Conclusion}
This paper bounded worst-case risk when only mean recovery times are known. The upper bound reflects how often the adversary can strike and how long outages overlap, and feasible strategies give the lower bound. Across 13 scenarios, the relative gap was at most about 1.3\% on the IEEE 123-node feeder and had a median of 10.2\% on the 240-node system.

Faster detection helps more when no single outage causes load loss. On the 240-node system, load is lost only when outages overlap, and faster detection leaves fewer terminals latent together. Shortening the mean dwell time from 180~days to one day reduced worst-case risk by over 98\%. On the IEEE 123-node feeder, the same change reduced it by only about 12\% because immediate strikes already caused most of it.

The bounds showed which defense option to choose. Over all distributions with the given means, the lowest risk equals that of striking at every opportunity. On the IEEE 123-node feeder, this result decided all 276 option pairs: 43\% have the same order for every distribution, and the others do not. Hardening or faster recovery at terminal~1 reduced the upper bound most because its outage alone interrupts the entire feeder. On the 240-node system, no pair had such an order, but the bounds ordered 327 of 351 pairs (93\%) by worst-case risk when the expected remaining recovery time never exceeds the mean. Faster recovery at terminal~5 was the best of 27 options because it shortens two of the three most harmful overlaps. Assuming exponential recovery understated base-case risk by at least 56\%, reversed 38 of these orderings, and ranked hardening terminal~5 first.

Two limitations remain. First, recovery times are assumed independent, so the intervals do not cover recoveries delayed by the same cause. Second, the intervals are wider for large networks and strikes timed to the load, with upper-to-lower ratios up to 2.98 and 2.16, respectively, so fewer options can be ordered. Future work will cover correlated recovery times and tighten the bounds for large networks and timed strikes.

\section*{Acknowledgment}
ChatGPT and Gemini assisted in reviewing and improving the code used in this study. The authors take full responsibility for all content.

\bibliographystyle{IEEEtran}
\bibliography{refs}

\clearpage
\appendices
\setcounter{equation}{0}
\setcounter{figure}{0}
\setcounter{table}{0}
\renewcommand{\theequation}{S\arabic{equation}}
\renewcommand{\thefigure}{S\arabic{figure}}
\renewcommand{\thetable}{S\arabic{table}}
\makeatletter\setlength{\@fptop}{0pt}\setlength{\@dblfptop}{0pt}\makeatother
\section{Proofs for the Mean-Only Bound}\label{app:bounds}
Fix $G\in\mathcal{G}(m)$ and $\pi\in\Pi$. For a horizon $T$, a share is the expected time in $[0,T]$ divided by $T$, and a rate is the expected number of events divided by $T$. All of them are bounded, because accepted infiltrations are a subset of the opportunities and every strike consumes one infiltration. Choose horizons along which the average loss converges to $R(\pi,G)$ and a subsequence along which the finitely many shares and rates converge. The relations below hold for every such limit.

\subsection{Proof of Lemma~\ref{lem:flows}}
The configuration before an event is determined by the observed history. The accepted opportunities of $i$ in $(C,A)$ are therefore a thinning of a Poisson process with rate $a_i$, which gives $e_i(C,A)\le a_ip(C,A)$. The dwell time is exponential and independent of the history, so detections of $j\in C\setminus A$ occur at rate $\delta_jp(C,A)$.

Let $N(T)$ count the strikes on $j$ in $[0,T]$. Whether the $k$th strike occurs in $[0,T]$ is known before its recovery time $U_j$ is drawn. By Wald's identity~\cite{ross1996stochastic}, the recovery times that start in $[0,T]$ have expected sum $m_j\E[N(T)]$. The struck time differs from this sum by the part $O_T$ of the last recovery after $T$. For every $b>0$, $\E[O_T]\le b+\E[N(T)]\E[(U_j-b)_+]$ with $\E[N(T)]\le a_jT$, so $\E[O_T]/T$ vanishes as first $T$ and then $b$ grow. Hence $x_j=m_js_j$, and completions occur at the same rate $s_j$ because the two counts differ by at most one. An infiltration requires a secure terminal, so $s_j\le a_j(1-x_j)$ and thus
\begin{equation}
s_j\le\frac{a_j}{1+a_jm_j},\qquad x_j\le q_j.
\label{eq:strikerate}
\end{equation}

The potential $\Phi(C_t,A_t)$ is bounded and changes only at infiltrations, detections, strikes, and completions. The expected sum of its changes divided by $T$ therefore vanishes.

\subsection{Proof of Lemma~\ref{lem:charging}}
\emph{Infiltration budget.} Consider an infiltration of $i$ in $(C,A)$ and an instant assigned to it, with struck set $S$. Every other member of $S$ was infiltrated earlier and has not been secure since. Hence $S-i\subseteq C$ and $v_i(S-i)\le v_i(C)$. All assigned instants lie in the recovery of $i$ that follows. Its duration is drawn at the strike, so the expected assigned time is at most $m_i$. A companion $j$ that was latent in $(C,A)$ is struck later, and the assigned instants with $j$ struck also lie in that one recovery of $j$, which gives $\min(m_i,m_j)$. If $j$ was already struck, only $m_i$ is available, because means alone do not limit the rest of a recovery in progress. Summing over all infiltrations of $i$ gives the first term of \eqref{eq:payment}.

\emph{Strike budget.} While $i$ is the last-struck member of $S$, all other members were struck earlier and remain struck. Hence $S-i\subseteq A$ and $g_i(S-i)\le g_i(A)$, and the assigned time is at most the recovery time drawn at this strike.

\emph{Coverage budget.} Attach a dwell time and a recovery time to every opportunity, accepted or not. Terminal $j$ is compromised at time $t$ only if one of its opportunities arrived before $t$ within the sum of its two marks. Let $H(t)$ be the set of these terminals when the opportunity processes are extended to all negative times. By the marking theorem~\cite{kingman1993poisson}, the number of such opportunities of $j$ is Poisson with mean $a_j(1/\delta_j+m_j)$, so each $j$ belongs to $H(t)$ independently with probability $r_j$. At every opportunity of $i$ at time $u$, the set $H(u)-i$ contains $C-i$ and is independent of the marks of $i$. The products of the recovery mark and $w_i(H(u)-i)$, summed over all opportunities in $[0,T]$, have expectation $Ta_im_i\E[w_i(H_i)]$ and dominate the assigned time weighted by $w_i(S-i)$.

\emph{Pair budget.} Let $X$ be the share of time with both $j$ and $k$ struck, and let $a_ja_k>0$, since $X=0$ otherwise. Count the onset of a joint outage before the last recovery time is drawn. First consider onsets for which both terminals were latent together during their current compromises. Let $t_0,t_j,t_k$ be the mean times until both are latent if every opportunity is accepted and nothing is struck, starting with neither, only $j$, or only $k$ latent. The first event gives
\begin{equation}
t_0=\frac{1+a_jt_j+a_kt_k}{a_j+a_k},\quad
t_j=\frac{1+\delta_jt_0}{a_k+\delta_j},\quad
t_k=\frac{1+\delta_kt_0}{a_j+\delta_k},
\label{eq:meeting}
\end{equation}
whose solution is $t_0=1/\kappa_{jk}$. Between two such onsets, both terminals must be infiltrated again and become latent together. Driven by the same opportunities and detection clocks, a pair that starts secure after the first onset and is never struck contains the latent set of the actual pair until both are latent, so this happens no earlier than for the auxiliary pair. The waiting times of successive auxiliary pairs are independent with mean $t_0$, so these onsets have rate at most $\kappa_{jk}$~\cite{ross1996stochastic}, each with an expected joint outage of at most $\max(m_j,m_k)$. At every other onset, one terminal was infiltrated while the other was struck. Infiltrations of $k$ while $j$ is struck and $k$ is secure have rate at most $a_k(x_j-X)$, and each leads to an expected joint outage of at most $m_k$. This gives the inequality below \eqref{eq:pair}. Solving it for $X$ with $x_j\le q_j$, $x_k\le q_k$, and $X\le\min(x_j,x_k)$ gives $c_{jk}$. \hfill$\blacksquare$

\subsection{Proof of Theorem~\ref{thm:certificate}}
At instants without a struck terminal the loss is zero. Averaging \eqref{eq:pointwise} over the other instants bounds $R(\pi,G)$ by $\rho$ plus the payments. Lemma~\ref{lem:flows} bounds the sum with $\lambda_j$ by $\sum_j\lambda_jq_j$, and Lemma~\ref{lem:charging} bounds the sum with $\theta_{jk}$ by $\sum_{j<k}\theta_{jk}c_{jk}$, the sum with $w_i$ by $\sum_ia_im_i\E[w_i(H_i)]$, and the sums with $v_i$, $\chi_{ij}$, and $g_i$ by the event terms of \eqref{eq:payment}. The sum with $\psi$ equals $\sum_{C,A}p(C,A)\psi(A)$.

Now add the average drift of $\Phi$, which is zero, with each completion increment replaced by its maximum $\eta_j$. The strike terms are
\begin{align}
&\sum_{C,A}\sum_{i\in C\setminus A}s_i(C,A)\big[\Delta_{S_i}\Phi+J_i(A)\big]\nonumber\\
&\qquad\le\sum_i\xi_is_i\le\sum_i\frac{a_i\xi_i}{1+a_im_i}
\label{eq:striketerms}
\end{align}
by \eqref{eq:xi} and \eqref{eq:strikerate}. The infiltration terms are $e_i(C,A)[\Delta_{I_i}\Phi+B_i(C,A)]$ with $0\le e_i(C,A)\le a_ip(C,A)$, hence at most $a_ip(C,A)$ times the positive part of the bracket. Completions contribute $\eta_jx_j/m_j=\sum_{C,A:\,j\in A}p(C,A)\eta_j/m_j$. Together with the detection terms and $\psi$, these terms form the average of the expression in braces in \eqref{eq:gamma} with weights $p(C,A)$, which is at most $\gamma$. \hfill$\blacksquare$

\subsection{Proofs of Corollary~\ref{cor:closed} and Propositions~\ref{prop:cover} and~\ref{prop:comparison}}
With $\lambda$ alone, $\gamma=\xi_i=0$ and $\rho=\max_S[F(S)-\sum_{j\in S}\lambda_j]$, where $S=\emptyset$ contributes zero. With $w_i(T)=\max_{B\subseteq T}F(B+i)$ alone, $w_i$ is monotone and $w_i(S-i)\ge F(S)$ for every $i\in S$, so $\rho=\gamma=\xi_i=0$ and only the last sum of \eqref{eq:certificate} remains.

For Proposition~\ref{prop:cover}, \eqref{eq:cover} bounds $R(\pi,G)$ by the sum over $b$ of the long-run averages of $F_b(A_t\cap B_b)$. With respect to the history of all terminals, the opportunities of $i\in B_b$ still form a Poisson process of rate $a_i$, and its dwell and recovery times are independent of the past. The proof above uses no other property of the strategy, so each average is at most $\Rup_b$.

For Proposition~\ref{prop:comparison}, the first test gives $R^x(G)\le\Rup^x<I^y\le R^y(G')$. If $\Rlo^x>I^y$, some $G$ gives $x$ a risk of at least $\Rlo^x$, and by Theorem~\ref{thm:infimum} some $G'$ gives $y$ a risk below $\Rlo^x$. The second test gives $R^{\star,x}\le\Rup^x<\Rlo^y\le R^{\star,y}$. Theorem~\ref{thm:nbue} gives the same chain for NBUE recovery. Deterministic recovery is NBUE, so $\Rup^x_{\rm N}$ also bounds the risk of $x$ under it, and the batch strategy gives $y$ a risk of at least $\Rlo^y_{\rm b}$. \hfill$\blacksquare$

\subsection{Details of the Proof of Theorem~\ref{thm:infimum}}
\emph{Same risk.} The adversary sees marks and ticks only through the outages after its strikes. Each mark matters at most once, at the first strike after its opportunity, and the clock has independent increments. Given the observed history at a strike on $i$, the outage is therefore nonzero with probability $\alpha$ and then exponential with mean $m_i/\alpha$, independently of all other terminals. This is a draw from $G_i$, so $(C_t,A_t)$ has the same law as in the original model for every $\pi$.

\emph{Rate of ticks.} Let $p_i$ be the limiting share of time with $i$ latent. Infiltrations of $i$ occur at a rate of at most $a_i(1-p_i)$ and detections at rate $\delta_ip_i$. Hence $\delta_ip_i\le a_i(1-p_i)$, which gives $p_i\le a_i/(a_i+\delta_i)$. The clock is independent of the past, so it ticks while $i$ is latent at rate $(\alpha/m_i)p_i$. The mark of the opportunity that made $i$ latent is independent of these ticks, so the outage at the next strike has mean $\alpha(m_i/\alpha)=m_i$. The share of time with $i\in A_t\setminus\hat A_t$ is thus at most $\alpha p_i\le\alpha a_i/(a_i+\delta_i)$, and each such instant adds at most $M_i$ to the bound on the load loss.

\subsection{Proof of Theorem~\ref{thm:pair}}
Strike both terminals whenever both are latent, with deterministic recovery. Both terminals are secure again at time $m$ after each strike. The cycles are independent with mean length $t_0+m$, where $t_0=1/\kappa_{12}$ by \eqref{eq:meeting}, and each loses $fm$. This gives the right-hand side of \eqref{eq:pairexact} as a lower bound.

For the upper bound, let $f=1$ without loss of generality, $g=m/(m+t_0)$, and let $t_1,t_2$ be the times in \eqref{eq:meeting} for terminals 1 and 2. Set all prices to zero except
\begin{gather*}
\Phi(\{i\})=g(t_0-t_i),\quad \psi(\{1,2\})=1-v,\\
\Phi(\{1,2\})=\Phi(\{1\})+\Phi(\{2\}),\\
v_1(\{2\})=v_2(\{1\})=v=\frac{g}{m}(t_1+t_2-t_0),
\end{gather*}
with $\Phi(C,A)=\Phi(C)$. They are admissible. With $D=a_1-a_2$, $X=1/(a_2+\delta_1)$, and $Y=1/(a_1+\delta_2)$, solving \eqref{eq:meeting} gives
\begin{equation}
t_1+t_2-t_0=\frac{(1+DX)(1-DY)}{a_1a_2(X+Y)}>0,
\end{equation}
since $-DX<1$ and $DY<1$. Moreover, $t_i\le t_0$ because $\kappa_{12}\le\min(a_1,a_2)$. Both payments for $S=\{1,2\}$ sum to $v+\psi(S)=1$, so $\rho=0$. No strike changes $\Phi$, so $\xi_i=0$, and $\eta_i=-\Phi(\{i\})$. It remains to evaluate \eqref{eq:gamma}. From \eqref{eq:meeting}, the expression in braces equals
\begin{align*}
(\emptyset,\emptyset):&\ \textstyle\sum_ia_ig(t_0-t_i)=g,\\
(\{1\},\emptyset):&\ a_2gt_1-\delta_1g(t_0-t_1)=g,\\
(\{1\},\{1\}):&\ g-(1/m-\delta_1)\Phi(\{1\})\le g,\\
(\{1,2\},\{1,2\}):&\ 1-v-\Phi(\{1,2\})/m=1-gt_0/m=g,
\end{align*}
where $\Phi(\{2\})+mv=gt_1$ was used in the second and third lines. The configurations with $1$ and $2$ interchanged are analogous. With $C=\{1,2\}$ and $A=\emptyset$ or one struck terminal, all terms are nonpositive. Hence $\gamma=g$, all other terms of \eqref{eq:certificate} vanish, and $\Rup=g$. The prices are also admissible in Theorem~\ref{thm:nbue}, and deterministic recovery is NBUE, so \eqref{eq:pairexact} is also the worst case over NBUE recovery. \hfill$\blacksquare$

In the example of Section~III-B, $\kappa_{12}=2a^2/(3a+\delta)=0.278$ per year with $a=2$ and $\delta=22.8$ per year, so $t_0=3.60$~years. Then $8760\,\kappa_{12}m/(1+\kappa_{12}m)=2.22$~h per year, whereas \eqref{eq:pair} allows 2.27~h. The potential removes this gap. If the load loss is a sum $\sum_bf_b\mathbf 1\{B_b\subseteq S\}$ over disjoint pairs $B_b$ that each satisfy the conditions of Theorem~\ref{thm:pair}, the worst-case risk is the sum of the terms \eqref{eq:pairexact}. The upper bound follows from Proposition~\ref{prop:cover}, and playing the stated strategy on each pair attains it.

\subsection{How Risk Grows With the Infiltration Rate}
\begin{proposition}\label{prop:order}
Let $k$ be the smallest number of terminals whose joint outage causes load loss, $F_{\max}=\max_SF(S)$, and $\bar r_j=a_j(1/\delta_j+m_j)$. Then
\begin{align}
\sum_{|S|=k}F(S)\prod_{j\in S}q_j\prod_{j\notin S}(1-q_j)&\le\Rw\nonumber\\
&\hspace{-6em}\le F_{\max}\sum_{i\in\N}a_im_i\sum_{\substack{Q\subseteq\N-i\\|Q|=k-1}}\ \prod_{j\in Q}\bar r_j.
\label{eq:order}
\end{align}
If all $a_i>0$ and are multiplied by $\epsilon$, $\Rw$ is of order $\epsilon^k$ as $\epsilon\to0$.
\end{proposition}
\begin{IEEEproof}
The left-hand side is part of \eqref{eq:independent}. In the coverage bound of Corollary~\ref{cor:closed}, the maximum is zero if $|H_i|<k-1$ and at most $F_{\max}$ otherwise. By the union bound, $\Prob(|H_i|\ge k-1)$ is at most the inner sum in \eqref{eq:order}, since $r_j\le\bar r_j$. Both sides are of order $\epsilon^k$.
\end{IEEEproof}
On the IEEE 123-node feeder $k=1$, and on the 240-node system $k=2$. A fourfold $a_i$ thus multiplies the risk by about $4$ and $16$, as observed in Scenarios~7 and~3. The left-hand side of \eqref{eq:order} does not depend on $\delta_j$. Faster detection suppresses strikes that require several terminals to be latent together, but not immediate strikes.

\subsection{Parameters Known Only Within Ranges}
\begin{proposition}\label{prop:ranges}
Let $a_i\in[a_i^-,a_i^+]$, $\delta_i\in[\delta_i^-,\delta_i^+]$, and $m_i\in[m_i^-,m_i^+]$. For fixed prices, evaluate \eqref{eq:certificate} with $a_i^+$, $\delta_i^-$, and $m_i^+$ in all budgets, in $q_j$, and in $r_j$, with $a_i^+\xi_i/(1+a_i^+m_i^-)$ for the strike terms, with an upper bound on $c_{jk}$ over the ranges, and with the largest values of $\delta_j\Delta_{D_j^{\rm det}}\Phi$ and $\eta_j/m_j$ on the ranges in \eqref{eq:gamma}. The result bounds the worst-case risk for all parameters in the ranges.
\end{proposition}
\begin{IEEEproof}
The prices do not depend on the parameters, and $\rho$ contains none of them. Every other term in the proof of Theorem~\ref{thm:certificate} is at most the stated value. In particular, the budgets increase with $m$, the expectation $\E[w_i(H_i)]$ increases with every $r_j$ because $w_i$ is monotone, and the infiltration terms are nonnegative multiples of $a_i$.
\end{IEEEproof}
One certificate thus covers a whole set of threat scenarios. Table~\ref{tab:ranges} gives the resulting intervals.

\subsection{Batch Bound and Two-Valued Recovery Times}
Without further strikes, the probability that an initially secure terminal is latent at $t$ is $\ell_i(t)=a_i(1-e^{-(a_i+\delta_i)t})/(a_i+\delta_i)$. At the end of a batch on $B$, it is $\ell_i(T_B-m_i)$ for $i\in B$, since recovery restores the secure state. For $i\notin B$, it is $\ell_i(T_B)+\mathbf 1_{\{i\in L\}}e^{-(a_i+\delta_i)T_B}$. Independence gives the distribution of the next latent set.

Terminals with $a_i=0$ stay secure. If all $a_i$ vanish, the risk is zero. Otherwise, action $u$ in latent set $L$ has expected energy not supplied $r_u$, mean duration $d_u$, and transition row $P_u$. For waiting, $d_u^{-1}=\sum_{i\notin L}a_i+\sum_{i\in L}\delta_i$, and the probability of each event is its rate times $d_u$. With $V_0=0$ and $\Delta t=\frac12\min_{L,u}d_u$, uniformized value iteration~\cite{puterman1994markov} computes
\begin{align}
\omega_k(L)&=\max_u\frac{r_u+P_uV_k-V_k(L)}{d_u},\nonumber\\
V_{k+1}(L)&=V_k(L)+\Delta t\,\omega_k(L),\quad
\Rlo_{\rm b}=\min_L \omega_k(L).
\label{eq:batchbound}
\end{align}
Fix $k$, let $u(L)$ be a maximizing action, and let $\mu$ be the stationary distribution of the embedded chain in a recurrent class of this strategy. Multiplying $r_u+P_uV_k-V_k(L)\ge d_u\Rlo_{\rm b}$ by $\mu(L)$ and summing gives $\sum_L\mu(L)r_{u(L)}\ge\Rlo_{\rm b}\sum_L\mu(L)d_{u(L)}$, because $\mu P=\mu$. Every recurrent class therefore has an average loss of at least $\Rlo_{\rm b}$, for every iterate $k$ and without a convergence test.

For unequal means, the two-valued recovery times equal $b_j$ with probability $m_j/b_j$ and zero otherwise. The choices are $b_j=m_j$, $b_j=\max(m_j,c)$ for each distinct mean $c$, and $b_j=2\max_im_i$. A positive delay between decisions allows observation of any zero-duration recovery. Each delayed strategy is feasible, so the limiting risk as the delay vanishes also bounds $\Rw$ from below.

\section{Proofs for NBUE Recovery and Detection-Rate Floors}\label{app:nbue}
\subsection{Remaining Recovery Time}
\begin{lemma}\label{lem:residual}
Let the recovery times of terminal $j$ be NBUE with mean $m_j$, and let $\tau$ be a stopping time of the observed history. On the event that $j$ is struck at $\tau$, the expected remaining recovery time, given the history before $\tau$, is at most $m_j$.
\end{lemma}
\begin{IEEEproof}
Fix the $k$th strike on $j$ and let $R$ be its recovery time. Let $\omega$ collect all other random elements, including the randomization of the adversary. In a modified system this one recovery never ends. Let $\sigma'(\omega)$ be the time of the $k$th strike, $\tau'(\omega)$ the stopping time, and $u'=\tau'-\sigma'$ in the modified system. Both systems coincide until the recovery ends, so the event that $j$ is in its $k$th recovery at $\tau$ equals $\{\sigma'\le\tau'<\infty,\,R>u'\}$, and $\tau=\tau'$ on it. Since $R$ is NBUE and independent of $\omega$, $\E[(R-u')_+\mid\omega]\le m_j\Prob(R>u'\mid\omega)$ on $\{\sigma'\le\tau'<\infty\}$. Every event of the history before $\tau$ within the $k$th recovery is the intersection of $\{R>u'\}$ with an event determined by $\omega$. Integrating over such events and summing over $k$ gives the claim.
\end{IEEEproof}

\subsection{Proof of Theorem~\ref{thm:nbue}}
\emph{Subset prices.} Consider an infiltration of $i$ in $(C,A)$ and the assigned instants at which all members of $Q$ are struck. As in Appendix~\ref{app:bounds}, $Q\subseteq C$, and each member is in one and the same recovery at all these instants. Their total length is at most the new recovery time of $i$ and, for each member of $Q$, at most a recovery time drawn later or the remaining time of a recovery in progress. By Lemma~\ref{lem:residual}, the expected minimum is at most $\tau_i(Q)$. Hence
\begin{align}
&\sum_{S\ni i}z_i(S)\!\!\sum_{\emptyset\ne Q\subseteq S-i}\!\!c_i(Q)\nonumber\\
&\qquad\le\!\!\sum_{C,A:\,i\notin C}\!\!e_i(C,A)\!\!\sum_{\emptyset\ne Q\subseteq C}\!\!\tau_i(Q)c_i(Q).
\label{eq:subsetbudget}
\end{align}
The case $Q=\{j\}$ gives the coefficient $\min(m_i,m_j)$ of $\chi_{ij}$ also for a struck companion. The same argument at a strike, with $Q\subseteq A$, gives the budget of $c'_i$.

\emph{Remaining-time prices.} Let $u_j(t)$ be the remaining recovery time of $j\in A_t$ and
\begin{equation}
Y_t=\Phi(C_t,A_t)+\sum_{j\in A_t}\beta_j(A_t-j)\,u_j(t).
\label{eq:Yt}
\end{equation}
By Lemma~\ref{lem:residual}, $\E[Y_t]$ is bounded, so $Y$ has no long-run drift. Between events it decreases at rate $\sum_{j\in A_t}\beta_j(A_t-j)$. At a completion of $j$, $u_j=0$ and the prices of the other struck terminals do not increase, so $Y$ changes by at most $\eta_j$. At a strike on $i$ in $(C,A)$, the new recovery adds $m_i\beta_i(A)$ in expectation, and the price of each $j\in A$ rises by $\beta_j(A-j+i)-\beta_j(A-j)\ge0$ per unit of a remaining time with mean at most $m_j$. These are the terms of $J_i^{\rm N}$ in \eqref{eq:nbuebudgets}. Repeating the proof of Theorem~\ref{thm:certificate} with $Y$ in place of $\Phi$ and with the budgets $B_i^{\rm N}$ and $J_i^{\rm N}$ gives the claim, where the drift between events contributes $-\sum_{j\in A}\beta_j(A-j)$ inside the maximum in \eqref{eq:gamma}. \hfill$\blacksquare$

\subsection{Detection-Rate Floors}
\begin{corollary}\label{cor:floor}
Let the dwell times $T_j^{\rm d}$ be independent of the history and satisfy, for all $s,t\ge0$ with $\Prob(T_j^{\rm d}>s)>0$,
\begin{equation}
\Prob(T_j^{\rm d}>s+t\mid T_j^{\rm d}>s)\le e^{-\delta_jt}.
\label{eq:floor}
\end{equation}
If $\Phi(C-j,A)\le\Phi(C,A)$ whenever $j\in C\setminus A$, then Theorems~\ref{thm:certificate} and~\ref{thm:nbue} remain valid.
\end{corollary}
By \eqref{eq:floor}, detections of a latent terminal $j$ occur at a rate of at least $\delta_j$ at every age and for every history, and scheduled inspections only add detections. Every detection changes $\Phi$ by a nonpositive amount, so the drift at the detections of $j$ is at most $\delta_j$ times the time average of $\Phi(C-j,A)-\Phi(C,A)$ over the instants with $j$ latent. This is the detection term of \eqref{eq:gamma}. In the coverage budget, \eqref{eq:floor} with $s=0$ bounds the mean dwell time by $1/\delta_j$, so $r_j$ remains an upper bound. In the pair budget, the dwell time is stochastically at most exponential with rate $\delta_j$ from every age. A pair with exponential clocks of rate $\delta_j$ therefore meets no later, and $\kappa_{jk}$ remains an upper bound on the onset rate. The rest of both proofs does not involve the dwell times. \hfill$\blacksquare$

\section{Limited Crews and Hourly Loads}\label{app:crew}
\subsection{Limited Number of Crews}
Each of $c$ crews serves at most one struck terminal~\cite{zeng2026enhancing}. A fixed priority order selects the set $\mathcal S(A)$ of up to $c$ served terminals, and interrupted work resumes later. The recovery work $W_j$ is drawn at the strike, is NBUE with mean $m_j$, and is revealed at completion. The outage of a terminal also includes waiting for a crew.

\begin{theorem}\label{thm:crews}
With $c$ crews in a fixed priority order and NBUE work, the risk of every strategy is at most the bound of Theorem~\ref{thm:nbue} with the following changes. The sums over $j\in A$ in \eqref{eq:gamma}, the maximum defining $\eta_j$, and the sum of $\lambda_j$ in \eqref{eq:rho} are restricted to served terminals. For $c<n$, set $w_i=\chi_{ij}=\theta_{jk}=0$, and replace $\tau_i(Q)$, and $m_i$ as the duration of $v_i$ and $g_i$ (with $Q=\emptyset$), by
\begin{equation}
\tau_i(Q;B)=\min_{p\in Q+i}\Big[m_p+\mathbf 1\{|H_p|\ge c\}\frac1c\sum_{j\in H_p}m_j\Big],
\label{eq:anchor}
\end{equation}
where $H_p$ contains the members of $B-p$ with higher priority than $p$, $B=A+i$ for a strike, and $B=C+i$ for an infiltration.
\end{theorem}
\begin{IEEEproof}
The argument for Lemma~\ref{lem:flows} applies to the recovery work, so the share of time $x_j^{\rm s}$ during which $j$ is served satisfies $x_j^{\rm s}=m_js_j\le q_j$. Only served terminals then pay $\lambda_j$, complete at rate $x_j^{\rm s}/m_j$, and reduce their remaining work. For the durations, consider an assignment to $i$ that begins with compromised or struck set $B$, and let $p\in Q+i$. At every assigned instant, either $p$ is served or all $c$ crews serve members of $H_p$. The first case lasts at most the remaining or newly drawn work of $p$. In the second case the work of $H_p$ decreases at total rate $c$, and this case requires $|H_p|\ge c$. A later infiltration or strike of a companion would change the assignment, so each member of $H_p$ contributes at most one remaining or new work, with mean at most $m_j$ by Lemma~\ref{lem:residual}, which also holds for work. Minimizing over $p$ gives \eqref{eq:anchor}.
\end{IEEEproof}

For $c\ge n$ there is no waiting and Theorem~\ref{thm:nbue} is recovered. The NBUE assumption is essential here. With means alone, a rare and very long recovery can hold the only crew while all terminals of lower priority are struck and wait, which causes substantial risk without any coordination.

\subsection{Hourly Loads}\label{app:time}
Let $F_h$ be the load loss in hour $h$ (also written $F_t$ at time $t$) of a periodic year of $N_{\rm h}=8760$ hours. Load-blind strategies do not observe the calendar and start at a uniformly distributed time of the year, so their risk is that of the average table $F=\frac1{N_{\rm h}}\sum_hF_h$. A timed strategy also observes the hour. Lemmas~\ref{lem:flows} and~\ref{lem:charging} do not involve the load loss. For any prices, \eqref{eq:certificate} therefore bounds the risk of timed strategies if $\rho$ is replaced by the average of its hourly values $\rho_h$.

A tighter bound charges high-load hours to the infiltrations that can reach them. For a base function $P\ge0$ with $P(\emptyset)=0$ and $T\subseteq\N-i$, let $\omega_{i,T}(t)=\max_{B\subseteq T}[F_t(B+i)-P(B+i)]_+$ and
\begin{align}
J_{i,T}(x)&=\min_{\beta\ge0}\Big\{m_i\beta+\sup_{r\ge0}\Big[\int_0^r\omega_{i,T}(x+u)\,\mathrm du-\beta r\Big]\Big\},\nonumber\\
K_{i,T}(t)&=\sup_{b\ge0}e^{-\delta_ib}J_{i,T}(t+b).
\label{eq:envelope}
\end{align}

\begin{proposition}\label{prop:window}
Let $\Rup(P)$ bound the long-run average of $P(A_t)$ for every strategy. The risk of every timed strategy is at most
\begin{equation}
\Rup(P)+\sum_{i\in\N}a_i\,\E\Big[\frac1{N_{\rm h}}\int_0^{N_{\rm h}}K_{i,H_i}(t)\,\mathrm dt\Big],
\label{eq:window}
\end{equation}
where $H_i$ contains each $j\ne i$ independently with probability $\min\{r_j,\,a_j/(a_j+\delta_j)+a_jm_j\}$.
\end{proposition}
\begin{IEEEproof}
At every instant, $F_t(A_t)\le P(A_t)+[F_t(A_t)-P(A_t)]_+$. Assign the second term to the last-infiltrated member $i$. The assigned instants lie in the recovery that follows the infiltration at time $t$, and their struck set is contained in $H(t)+i$ with the coverage set $H(t)$ of Appendix~\ref{app:bounds}. If $i$ is struck at time $x$ with recovery time $U$, the assigned energy is at most $\beta U$ plus the supremum in \eqref{eq:envelope} for every $\beta\ge0$. Since $\E[U]=m_i$, its expectation is at most $J_{i,H_i}(x)$. Let $b$ be the delay until the strike if the dwell time $D$ of this compromise were infinite. The delay may depend on the other terminals, but not on $D$, and the strike takes place only if $D>b$. Given $b$ and $H_i$, the expected energy is therefore at most $e^{-\delta_ib}J_{i,H_i}(t+b)\le K_{i,H_i}(t)$. The coverage set can also be built by generating the detections of $j$ from a Poisson process of rate $\delta_j$. Let $D_s$ be its first point after an opportunity at time $s$, and let $U_s$ be the attached recovery time. A strike at $x\le D_s$ ends by $D_s+U_s$, so the intervals $[s,D_s)$ and $[D_s,D_s+U_s)$ cover the compromise. An interval of the first kind covers $t$ only if an opportunity arrived after the last detection point, with probability $a_j/(a_j+\delta_j)$. The mean number of intervals of the second kind that cover $t$ is $a_jm_j$. The construction with the smaller probability is used for each $j$. By the Campbell formula~\cite{kingman1993poisson}, summing over the Poisson opportunities of $i$ and dividing by the horizon gives \eqref{eq:window}, because $K_{i,T}$ has period $N_{\rm h}$.
\end{IEEEproof}

The base functions are multiples of the hourly mean, the hourly peak, and its fractions, and the smallest resulting bound is reported. The lower bounds come from value iteration over one year with the hourly energies of deterministic batches. If one year of the selected strategy plus the change of the continuation value earns at least $b$ from every starting state, repeating the strategy gives a risk of at least $b/N_{\rm h}$.

\section{Certificate Evaluation for Large Networks}\label{app:urban}
\subsection{Structured Prices}
With \eqref{eq:structured}, let $w_i(T)=\bar w_i(|T|)+\sum_{j\in T}\zeta_{ij}$, $\psi(S)=-\sum_{j\in S}\omega_j$, and $g_i=0$, with nonnegative coefficients $\nu_{ij},\zeta_{ij},\chi_{ij},\theta_{jk},\lambda_j$ and nonnegative nondecreasing $\bar v_i,\bar w_i$. For $u$ compromised terminals, let $b_i(u)=[d_u+\phi_i+m_i\bar v_i(u)]_+$ for $u<n$ and $b_i(n)=0$. Put $\eta_j=-\phi_j-\min_rd_r$ and $\epsilon_j=\sum_{i\ne j}a_i[m_i-m_j]_+\chi_{ij}$. For $u\ge1$, define
\begin{align}
t_j(u)={}&\sum_{i\ne j}a_i\big[m_i\nu_{ij}+\min(m_i,m_j)\chi_{ij}\big]-a_jb_j(u)\nonumber\\
&-\min\Big\{\delta_j(d_{u-1}+\phi_j),\ \omega_j-\frac{\eta_j}{m_j}-\epsilon_j\Big\}.
\label{eq:tju}
\end{align}
\begin{proposition}\label{prop:sorting}
With these prices,
\begin{equation}
\gamma\le\max_{0\le u\le n}\Big\{\sum_{i\in\N}a_ib_i(u)+\sum\nolimits^{(u)}t_j(u)\Big\},
\label{eq:gamma_s}
\end{equation}
where $\sum^{(u)}$ is the sum of the $u$ largest values. The right-hand side takes $O(n^2\log n)$ operations.
\end{proposition}
\begin{IEEEproof}
Fix $(C,A)$ with $|C|=u$. The inequality $[x+h]_+\le[x]_++h$ for $h\ge0$ moves the terms with $\nu_{ij}$ and $\chi_{ij}$ out of the positive parts in \eqref{eq:gamma}. Collecting these terms by the companion $j\in C$, extending the sums to all $i\ne j$, and writing $\sum_{i\notin C}a_ib_i=\sum_ia_ib_i-\sum_{j\in C}a_jb_j$ leaves one term per $j\in C$. The two arguments of the minimum in \eqref{eq:tju} are the contributions of a latent and of a struck terminal $j$, so this term is at most $t_j(u)$. The sum over $C$ is at most the sum of the $u$ largest values.
\end{IEEEproof}
Sorting bounds the payments in \eqref{eq:rho} in the same way. For $|S|\le K$, \eqref{eq:rho} is evaluated with the computed load losses. For larger sets, $F(S)$ is replaced by an upper bound. Let $B_1,\ldots,B_p$ be the feeder blocks of a cluster, which share only the source bus when all ties between them are open. If $U_b(T)$ is the load loss of a feasible configuration of block $b$ for $T\subseteq B_b$ with these ties open, then
\begin{equation}
F(S)\le\sum_{b=1}^pU_b(S\cap B_b),
\label{eq:blocksum}
\end{equation}
because the source voltage is fixed and the flows of the blocks do not affect each other.

\subsection{Overlapping Groups}
Proposition~\ref{prop:cover} is applied with three families of functions $F_b$, namely tables on groups of six terminals, nonnegative multiples of $\mathbf 1\{T\subseteq S\}$ for sets $T$ of two to five terminals, and nondecreasing functions of $|S|$. A linear program selects the functions by minimizing the sum of their certificates subject to \eqref{eq:cover}. For clusters of up to 21 terminals, load-loss bounds are computed for all struck sets, and \eqref{eq:cover} is checked on every one of them. All selected certificates are recomputed from their prices.

\section{Further Results}\label{app:data}
\renewcommand{\arraystretch}{0.95}%
\subsection{From Load Loss to Defense Comparison}
\begin{figure*}[!t]
\centering
\includegraphics[width=0.87\textwidth]{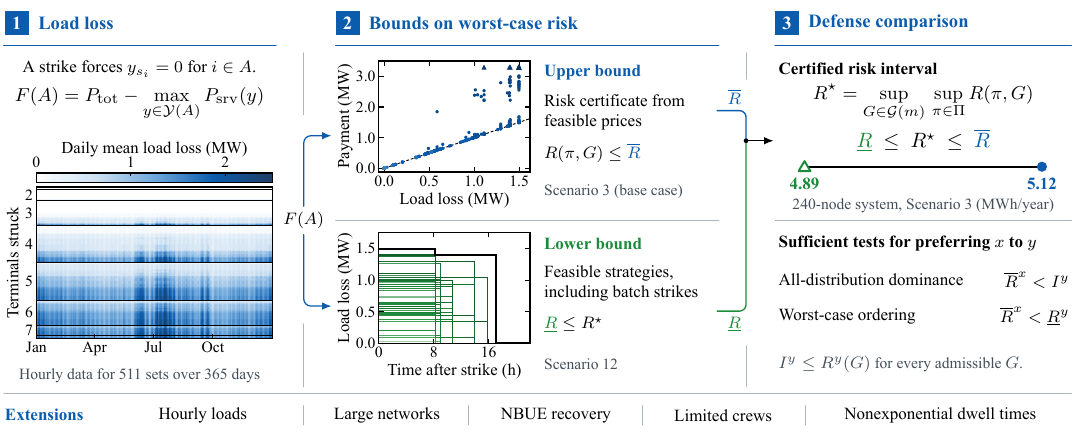}
\caption{From load loss to defense comparison on the 240-node system. The heat map groups 511 nonempty sets by the number of terminals struck. The scatter plot and risk interval use Scenario~3. The dashed line marks equality between LP payment and load loss. Triangles in the scatter plot indicate ten payments above 3.5~MW (maximum 28.03~MW). The lower plot uses Scenario~12 and shows the integrand of $E(B)$, which falls as terminals recover, for all 511 batches, with the nine-terminal batch in bold. The reported $\underline{R}$ is the largest lower bound of all evaluated strategies, including the batch bound $\underline{R}_{\mathrm{b}}$.}
\label{fig:framework}
\end{figure*}

Figure~\ref{fig:framework} follows the 240-node system through the three calculations. The restoration model gives the load loss of every struck set, the certificate covers it by payments, and the bounds order the defense options.

\subsection{Reference Bounds and Models}
Table~\ref{tab:all} complements Table~\ref{tab:classes}. The marginal and coverage bounds are those of Corollary~\ref{cor:closed}. The budget bound combines the limits on single and joint outages, the coverage budget, and the balance of each terminal's latent time, without balancing configurations.

The exact evaluations in Section~V-B comprise 429 for each of four IEEE 123-node load-loss tables (automatic control and Table~\ref{tab:phase}) and 341 for the 240-node system. They cover optimal and fixed strategies under exponential, Erlang, and hyperexponential recovery. None exceeds the corresponding upper bound. For 2000 random pairs of terminals that meet the conditions of Theorem~\ref{thm:pair}, the certificate with the prices of Appendix~\ref{app:bounds} agrees with \eqref{eq:pairexact} to within $5\times10^{-8}$ and the batch strategy to within $10^{-5}$ in relative terms. Fixed strategies were also simulated over 20{,}000 years in 1690 cases that include lognormal and deterministic recovery. In 22 cases the estimate was above the upper bound, and after 200{,}000 years by at most 0.1 standard errors. Independence of the recovery times is essential for this result. In a simulation where recovery is twelve times longer after joint strikes than after isolated ones, with the observed means used in the certificate, the risk exceeds it by 45\% on the 240-node system.

\begin{table*}[!t]
\caption{Reference Bounds and Reference Models in All Scenarios, With the IEEE 123-Node Intervals for Given Means (MWh/Year)}
\label{tab:all}
\centering
\footnotesize
\begin{tabular}{@{}cccccccrcccc@{}}
\toprule
 & \multicolumn{5}{c}{IEEE 123-node feeder} & \multicolumn{5}{c}{240-node system}\\
\cmidrule(lr){2-6}\cmidrule(l){7-11}
Sc. & Interval & Budget & Coverage & Marginal & Exponential & Budget & Coverage & Marginal & Exponential & Independent\\
 & & bound & bound & bound & recovery & bound & bound & bound & recovery & model\\
\midrule
1 & [99.89, 100.1] & 100.1 & 102.7 & 122.1 & 99.85 & 0.0975 & 0.187 & 38.42 & 0.0452 & 0.0452\\
2 & [100.4, 100.5] & 100.5 & 105.3 & 122.1 & 100.1 & 0.296 & 0.389 & 38.42 & 0.136 & 0.0452\\
3 & [106.1, 106.2] & 106.6 & 159.6 & 122.1 & 103.0 & 6.90 & 8.56 & 38.42 & 2.15 & 0.0452\\
4 & [107.6, 107.7] & 108.4 & 181.9 & 122.1 & 103.8 & 11.43 & 14.51 & 38.42 & 2.95 & 0.0452\\
5 & [111.3, 111.4] & 112.7 & 263.2 & 122.1 & 105.6 & 26.76 & 51.51 & 38.42 & 5.61 & 0.0452\\
6 & [114.6, 114.8] & 116.0 & 391.2 & 122.1 & 107.8 & 32.73 & 161.6 & 38.42 & 9.41 & 0.0452\\
7 & [25.53, 25.54] & 25.55 & 29.01 & 30.57 & 25.26 & 0.312 & 0.344 & 9.62 & 0.138 & 0.0028\\
8 & [298.9, 300.9] & 301.0 & 323.9 & 365.0 & 298.6 & 1.01 & 1.82 & 114.8 & 0.412 & 0.412\\
9 & [317.1, 318.2] & 320.2 & 485.4 & 365.0 & 308.0 & 22.05 & 27.22 & 114.8 & 6.48 & 0.412\\
10 & [332.6, 333.6] & 337.8 & 793.5 & 365.0 & 315.9 & 81.13 & 157.0 & 114.8 & 16.92 & 0.412\\
11 & [1{,}313, 1{,}330] & 1{,}351 & 3{,}417 & 1{,}436 & 1{,}249 & 353.4 & 789.7 & 452.0 & 74.93 & 6.91\\
12 & [174.0, 175.3] & 178.7 & 312.8 & 222.7 & 167.5 & 22.57 & 26.42 & 98.29 & 5.11 & 0.153\\
13 & [53.10, 53.57] & 55.17 & 126.0 & 63.66 & 51.99 & 7.48 & 10.45 & 22.05 & 1.52 & 0.0472\\
\bottomrule
\end{tabular}
\end{table*}

\subsection{Crews, Hourly Loads, and the Urban Network}
Tables~\ref{tab:timing}--\ref{tab:crews} list the intervals behind Section~V-E. For limited crews, terminals are prioritized by average marginal load loss, and the lower bounds are the larger of the best deterministic batch risk and the optimal risk with exponential work. On the 240-node system, the timed-strike bounds use Proposition~\ref{prop:window}. For the urban network, the load losses of sets of up to four terminals are computed directly for 136 terminals, and all 3.2~million struck sets are bounded for 57 terminals. The source voltage is fixed at 1.003~p.u. A nonlinear power flow confirms the load loss of 99.8\% of the 3.2~million struck sets for 57 terminals and about 94\% of the sets of up to four terminals for 136 terminals.

With $m_i=24$~h, the timed and load-blind intervals overlap for all but the longest mean dwell time. For the detection-rate floor of Corollary~\ref{cor:floor}, the optimized potentials already satisfy the monotonicity condition in 59 of the 65 cases (13 scenarios for the same four tables and the 240-node system).

\begin{table*}[!t]
\caption{240-Node Risk Intervals With Hourly Loads for Load-Blind (B) and Timed (T) Strikes (MWh/Year) and Bounds on T/B}
\label{tab:timing}
\centering
\footnotesize
\setlength{\tabcolsep}{3.2pt}
\begin{tabular}{@{}cccccccccc@{}}
\toprule
Dwell & \multicolumn{3}{c}{$a_i=0.5$ per year, $m_i=8$~h} & \multicolumn{3}{c}{$a_i=2$ per year, $m_i=8$~h} & \multicolumn{3}{c}{$a_i=2$ per year, $m_i=24$~h}\\
\cmidrule(lr){2-4}\cmidrule(lr){5-7}\cmidrule(l){8-10}
(days) & B & T & T/B & B & T & T/B & B & T & T/B\\
\midrule
1 & [0.0170, 0.0172] & [0.0170, 0.0252] & 1.00--1.49 & [0.276, 0.291] & [0.276, 0.418] & 1.00--1.51 & [0.828, 0.909] & [0.828, 1.39] & 1.00--1.67\\
10 & [0.177, 0.179] & [0.219, 0.265] & 1.22--1.49 & [3.04, 3.15] & [3.70, 4.99] & 1.18--1.64 & [9.11, 9.67] & [9.20, 13.98] & 1.00--1.53\\
16 & [0.290, 0.294] & [0.371, 0.452] & 1.26--1.56 & [4.89, 5.12] & [6.17, 8.58] & 1.20--1.75 & [14.67, 15.71] & [15.01, 23.81] & 1.00--1.62\\
23 & [0.427, 0.434] & [0.561, 0.693] & 1.29--1.62 & [6.92, 7.34] & [8.93, 13.08] & 1.22--1.89 & [20.73, 22.45] & [21.51, 35.65] & 1.00--1.72\\
56 & [1.07, 1.11] & [1.48, 2.02] & 1.34--1.89 & [13.77, 15.35] & [18.72, 31.57] & 1.22--2.29 & [41.24, 46.61] & [44.68, 85.54] & 1.00--2.07\\
180 & [2.97, 3.27] & [4.43, 7.28] & 1.35--2.45 & [22.77, 25.72] & [33.52, 59.82] & 1.30--2.63 & [68.16, 77.54] & [79.61, 172.3] & 1.03--2.53\\
\bottomrule
\end{tabular}
\end{table*}

\begin{table*}[!t]
\caption{Risk Intervals of the Urban Network (MWh/Year) and Upper-to-Lower Ratios}
\label{tab:city}
\centering
\footnotesize
\begin{tabular}{@{}cccccccc@{}}
\toprule
Infiltration & Dwell & \multicolumn{2}{c}{22 terminals} & \multicolumn{2}{c}{57 terminals} & \multicolumn{2}{c}{136 terminals}\\
\cmidrule(lr){3-4}\cmidrule(lr){5-6}\cmidrule(l){7-8}
(per year) & (days) & Interval & Ratio & Interval & Ratio & Interval & Ratio\\
\midrule
0.5 & 1 & [34.74, 34.79] & 1.00 & [84.09, 84.58] & 1.01 & [199.3, 203.2] & 1.02\\
0.5 & 16 & [34.74, 34.79] & 1.00 & [86.43, 89.33] & 1.03 & [239.0, 416.2] & 1.74\\
0.5 & 56 & [36.44, 36.54] & 1.00 & [121.8, 163.6] & 1.34 & [458.3, 1{,}130] & 2.47\\
2 & 1 & [139.2, 140.0] & 1.01 & [341.0, 349.4] & 1.02 & [822.8, 951.0] & 1.16\\
2 & 16 & [147.7, 149.1] & 1.01 & [514.2, 725.0] & 1.41 & [1{,}890, 4{,}741] & 2.51\\
2 & 56 & [198.8, 206.0] & 1.04 & [914.5, 1{,}250] & 1.37 & [2{,}735, 5{,}130] & 1.88\\
mixed & 1 & [271.2, 273.4] & 1.01 & [677.4, 710.9] & 1.05 & [1{,}556, 3{,}173] & 2.04\\
mixed & 16 & [292.4, 310.7] & 1.06 & [954.2, 1{,}595] & 1.67 & [3{,}010, 8{,}978] & 2.98\\
mixed & 56 & [372.2, 432.5] & 1.16 & [1{,}494, 2{,}389] & 1.60 & [3{,}917, 9{,}040] & 2.31\\
\bottomrule
\end{tabular}
\end{table*}

\begin{table}[!t]
\caption{Risk Intervals for Limited Crews and NBUE Work (MWh/Year)}
\label{tab:crews}
\centering
\footnotesize
\setlength{\tabcolsep}{1.4pt}
\begin{tabular}{@{}lccccc@{}}
\toprule
 & Dwell & One & Two & Three & Parallel\\
System & (days) & crew & crews & crews & recovery\\
\midrule
IEEE 123 & 1 & [100.6, 100.6] & [100.4, 100.5] & [100.4, 100.5] & [100.4, 100.5]\\
 & 16 & [107.2, 107.2] & [106.1, 106.2] & [106.1, 106.2] & [106.1, 106.2]\\
 & 180 & [118.5, 118.6] & [114.6, 114.7] & [114.6, 114.7] & [114.6, 114.7]\\
240-node & 1 & [0.282, 0.296] & [0.276, 0.288] & [0.276, 0.289] & [0.276, 0.289]\\
 & 16 & [5.36, 5.42] & [4.91, 5.00] & [4.89, 4.98] & [4.89, 4.96]\\
 & 180 & [27.39, 27.49] & [23.27, 25.46] & [22.80, 24.65] & [22.77, 24.24]\\
\bottomrule
\end{tabular}
\end{table}

\subsection{Parameter Ranges}
Table~\ref{tab:ranges} applies Proposition~\ref{prop:ranges} to the base case. The rate $a_i$, mean dwell time, and mean recovery time of every terminal are known only up to a common factor. The intervals enclose the largest worst-case risk over the ranges. The prices and the batch lower bound use the largest values of all three parameters.

\begin{table}[!t]
\caption{Largest Worst-Case Risk Over Parameter Ranges (MWh/Year)}
\label{tab:ranges}
\centering
\footnotesize
\begin{tabular}{@{}lcccc@{}}
\toprule
 & \multicolumn{2}{c}{IEEE 123-node} & \multicolumn{2}{c}{240-node}\\
\cmidrule(lr){2-3}\cmidrule(l){4-5}
Range & Interval & Ratio & Interval & Ratio\\
\midrule
exact & [106.1, 106.2] & 1.001 & [4.89, 5.12] & 1.046\\
$1/1.1$ to $1.1$ & [129.3, 129.4] & 1.001 & [7.11, 7.50] & 1.055\\
$1/1.25$ to $1.25$ & [168.5, 168.8] & 1.002 & [11.6, 12.5] & 1.074\\
$1/1.5$ to $1.5$ & [245.8, 246.4] & 1.002 & [22.6, 25.1] & 1.109\\
$1/2$ to $2$ & [444.6, 446.4] & 1.004 & [59.6, 67.9] & 1.141\\
\bottomrule
\end{tabular}
\end{table}

On the IEEE 123-node feeder the ratio stays below 1.005. On the 240-node system it grows from 1.046 to 1.141. The upper bound over the ranges is at most 0.012\% above the certificate at the largest values. With a factor of two, the worst-case risk is about four times that of the base case on the IEEE 123-node feeder and at least 11 times on the 240-node system, where large losses require joint outages.

\subsection{Load Level of the IEEE 123-Node Feeder}
Table~\ref{tab:load} repeats the base case with all loads multiplied by a common factor, using only the restricted LP. With automatic regulator control, which starts from the pre-outage taps, the interval is at most 0.2\% wide, all power flow models give the same load losses up to 110\% load, and the single-phase equivalent (1-ph.) understates the risk by 4\% at 120\% and 14\% at 130\%. With the pre-outage taps fixed, it understates the risk by 10\%--26\% up to 110\% load, so its error is not specific to the standard snapshot. At higher loads, these taps violate voltage limits after an outage of terminal~3, and the errors grow. P4 has lower risk than P3 for all recovery-time distributions up to 120\% load. At 130\%, where an outage of terminal~3 also causes load loss, this comparison is no longer certified.

Table~\ref{tab:models} counts the option pairs with certified all-distribution dominance when the taps stay fixed. At 120\% and 130\% load, the unbalanced model certifies that P3 and R3 have lower risk than Protect and Recover at terminals~2, 4, and~5. The linear model certifies the opposite for these 12 pairs, and the single-phase equivalent does so for the 8 pairs with terminals~2 and~4. With automatic regulator control, no two models certify opposite orders at any load level.

\begin{table}[!t]
\caption{Certified Pairs of 276 at Fixed Taps, IEEE 123-Node Feeder}
\label{tab:models}
\centering
\footnotesize
\setlength{\tabcolsep}{3.4pt}
\begin{tabular}{@{}lcccccccc@{}}
\toprule
Load (\%) & 60 & 70 & 80 & 90 & 100 & 110 & 120 & 130\\
\midrule
Unbalanced three-phase & 120 & 120 & 120 & 116 & 116 & 116 & 176 & 172\\
Linear three-phase & 120 & 120 & 116 & 116 & 116 & 116 & 140 & 140\\
\quad opposite order & 0 & 0 & 0 & 0 & 0 & 0 & 12 & 12\\
Single-phase equivalent & 44 & 44 & 44 & 78 & 78 & 120 & 120 & 120\\
\quad opposite order & 0 & 0 & 0 & 0 & 0 & 0 & 8 & 8\\
\bottomrule
\end{tabular}
\end{table}

\begin{table}[!t]
\caption{IEEE 123-Node Risk by Load Level (MWh/Year, Errors in \%)}
\label{tab:load}
\centering
\footnotesize
\setlength{\tabcolsep}{3pt}
\begin{tabular}{@{}ccccccccc@{}}
\toprule
Load & \multicolumn{5}{c}{Automatic control} & \multicolumn{3}{c}{Fixed taps}\\
\cmidrule(lr){2-6}\cmidrule(l){7-9}
(\%) & Interval & 1-ph. & $\Rup$, P4 & $I$, P3 & Pairs & Upper & 1-ph. & Linear\\
\midrule
60 & [63.66, 63.73] & 0 & 55.34 & 59.86 & 120 & 61.00 & $-24$ & $-1$\\
70 & [74.27, 74.35] & 0 & 64.57 & 69.83 & 120 & 71.16 & $-23$ & $3$\\
80 & [84.88, 84.98] & 0 & 73.79 & 79.81 & 120 & 84.73 & $-26$ & $1$\\
90 & [95.49, 95.60] & 0 & 83.01 & 89.79 & 120 & 98.39 & $-24$ & $-1$\\
100 & [106.1, 106.2] & 0 & 92.24 & 99.76 & 120 & 107.3 & $-23$ & $1$\\
110 & [116.7, 116.8] & 0 & 101.5 & 109.7 & 120 & 124.1 & $-10$ & 0\\
120 & [132.3, 132.4] & $-4$ & 115.6 & 125.8 & 120 & 184.0 & $-34$ & $-18$\\
130 & [159.6, 159.7] & $-14$ & 142.2 & 141.8 & 176 & 226.5 & $-42$ & $-25$\\
\bottomrule
\end{tabular}
\end{table}

\subsection{Defense Orders Under a Common Distribution}
In Table~\ref{tab:common}, all options use the same distribution, scaled by the means. It is deterministic or one of those in the proof of Theorem~\ref{thm:infimum}, where $\alpha=1$ is exponential recovery. Under deterministic recovery, the risk lies between the batch bound and the NBUE upper bound. For the other distributions, value iteration over the configurations gives the optimal risk to within a relative error of $10^{-7}$.

On the 240-node system, R5 has the lowest risk of the 27 options under deterministic recovery and P5 for every tested $\alpha$. Reversed pairs in the table have a certified order opposite to that under deterministic recovery. In total, 83 of 351 pairs have opposite certified orders under two of the distributions. In both directions, the difference exceeds 1\% for 73 of them, and also 0.01~MWh/year for 55. On the IEEE 123-node feeder, 16 of 276 pairs change order, and no difference exceeds 0.64\%.

Moderate distributions suffice to rule out all-distribution dominance. With deterministic recovery for one option and exponential recovery for the other, it is ruled out in both directions for all 351 pairs on the 240-node system and for 132 of the 156 pairs on the IEEE 123-node feeder. With $\alpha=0.4$ instead of exponential recovery, it is ruled out for all 156.

\begin{table}[!t]
\caption{Base-Case Risk and Orders Under One Distribution}
\label{tab:common}
\centering
\footnotesize
\setlength{\tabcolsep}{3.4pt}
\begin{tabular}{@{}lccccc@{}}
\toprule
 & \multicolumn{3}{c}{240-node risk (MWh/year)} & \multicolumn{2}{c}{Reversed pairs}\\
\cmidrule(lr){2-4}\cmidrule(l){5-6}
Distribution & Baseline & R5 & P5 & 240-node & 123-node\\
\midrule
Deterministic & [4.89, 4.96] & [3.45, 3.51] & [3.60, 3.65] & & \\
$\alpha=1$ & 2.15 & 1.61 & 1.53 & 38 & 4\\
$\alpha=0.7$ & 1.44 & 1.06 & 0.994 & 53 & 7\\
$\alpha=0.4$ & 0.786 & 0.563 & 0.522 & 65 & 7\\
$\alpha=0.2$ & 0.380 & 0.266 & 0.245 & 73 & 9\\
$\alpha=0.1$ & 0.188 & 0.130 & 0.119 & 77 & 9\\
$\alpha=0.05$ & 0.0953 & 0.0655 & 0.0593 & 79 & 10\\
$\alpha=0.02$ & 0.0452 & 0.0304 & 0.0274 & 54 & 12\\
Limit $I$ & 0.0452 & 0.0274 & 0.0274 & 42 & 7\\
\bottomrule
\end{tabular}
\end{table}

\subsection{Best Option Under Other Strengths and Scenarios}
Table~\ref{tab:strength} repeats the comparison of Fig.~\ref{fig:priority}(a). In the upper part, the options change $a_i$, $\delta_i$, or $m_i$ by a factor $c$ instead of four. Faster recovery at terminal~5 is certified as the best of the 27 options at every strength from 1.5 to 10. In the lower part, $c=4$ and the scenario changes. With mean dwell times of 56 and 180~days (Scenarios~5 and~6), the best option moves to faster recovery at terminal~7. In Scenarios~2 and~12, the bounds narrow the 27 options to two at a single terminal, and the upper bound and the reduction refer to the first one listed.

\begin{table}[!tb]
\caption{Best of 27 Options, 240-Node System, NBUE (MWh/Year)}
\label{tab:strength}
\centering
\footnotesize
\setlength{\tabcolsep}{3.6pt}
\begin{tabular}{@{}lcccc@{}}
\toprule
 & Best & Upper & Lowest bound & Reduction\\
Setting & option & bound & of the others & (at least)\\
\midrule
$c=1.5$ & R5 & 4.318 & 4.322 & 11.7\%\\
$c=2$ & R5 & 3.993 & 4.039 & 18.4\%\\
$c=3$ & R5 & 3.673 & 3.755 & 24.9\%\\
$c=4$ (base) & R5 & 3.515 & 3.603 & 28.1\%\\
$c=6$ & R5 & 3.364 & 3.449 & 31.2\%\\
$c=10$ & R5 & 3.256 & 3.324 & 33.4\%\\
\midrule
Scenario 2 & R5 or P5 & 0.179 & 0.201 & 35.1\%\\
Scenario 5 & R7 & 9.005 & 9.396 & 34.6\%\\
Scenario 6 & R7 & 15.32 & 15.47 & 32.7\%\\
Scenario 9 & R5 & 10.78 & 10.80 & 26.4\%\\
Scenario 12 & P7 or R7 & 6.888 & 7.359 & 35.6\%\\
\bottomrule
\end{tabular}
\end{table}

\end{document}